\documentclass[11pt,letterpaper]{article}
\ifdefined\pdfminorversion
\fi

\usepackage[letterpaper,margin=0.88in]{geometry}
\usepackage{amsmath,amssymb,mathtools,bm,amsthm}
\newtheorem{theorem}{Theorem}
\newtheorem{corollary}{Corollary}
\newtheorem{proposition}{Proposition}
\allowdisplaybreaks
\usepackage{booktabs,array}
\usepackage[f]{esvect}
\usepackage{graphicx,float}
\usepackage{tikz}
\usepackage{pgfplots}
\pgfplotsset{compat=1.18}
\usepackage{cite}
\usepackage{longtable,needspace}
\usepackage[section]{placeins}

\usepackage[hidelinks,bookmarksopen=false,pdfpagemode=UseNone]{hyperref}

\title{Feynman Boundary Analysis, Moment Expansion and Double-Exponential Quadrature for Four-Centre Electron-Repulsion Integrals}
\author{Hassan Safouhi \\[1ex]
Campus Saint-Jean, University of Alberta,\\
\small Edmonton (Alberta), Canada\\
hsafouhi@ualberta.ca}

\date{}

\begin{document}
\maketitle


\vspace*{0.25cm}
{\bf \large Abstract}. \hskip 0.10cm We consider four-centre electron-repulsion integrals over $B$ functions in a Fourier representation involving two Feynman parameters and a semi-infinite radial integral. The exponential damping of the radial integrand is nonuniform in the Feynman parameters. We derive the endpoint and corner asymptotics and show how the angular factor can eliminate the leading corner contribution. For fixed interior Feynman parameters, we establish the exact domain of absolute convergence of the moment expansion and bound its truncation error by the magnitude of the first omitted term. At small frequencies, we quantify the cancellation in the $S$-transformed integral and show that the cancellation factor of the original spherical Bessel integral tends to one. These results are independent of the quadrature method. We compare direct and $S$-transformed double-exponential quadrature and evaluate the transformed amplitude and the moments using finite representations of half-integer Macdonald functions. Complete four-centre integrals over Slater-type functions are checked against independent Gaussian calculations. For a nearly coplanar geometry, using the moment expansion at small frequencies reduces the relative error from approximately $10^{-4}$  to $10^{-14}$ without increasing the resolution of the Fourier-type quadrature.

\vspace*{0.25cm}

\clearpage
\section{Introduction}

The evaluation of four-centre electron-repulsion integrals is one of the most computationally demanding tasks in molecular electronic-structure calculations. These integrals describe the Coulomb interaction between electronic charge distributions and must be computed repeatedly in calculations based on atom-centered orbital expansions, often with an accuracy of at least ten significant digits. Their evaluation is particularly difficult when using exponential-type functions (ETFs), including Slater-type functions (STFs), because of the absence of a product theorem similar to that available for Gaussian-type functions. The large number of molecular integrals involved further increases the computational challenge.

Fourier-transform formalism \cite{Trivedi-Steinborn-27-670-83,Grotendorst-Steinborn-38-3857-88} has led to analytic representations for four-centre electron-repulsion integrals. Steinborn and Homeier \cite{Steinborn-Homeier-24-349-90} investigated the numerical properties of these representations and showed that sharp peaks in the integrand may considerably slow the convergence of the numerical quadrature. To improve convergence, they developed quadrature schemes based on M\"obius transformations, particularly suited to integrands exhibiting a sharp peak near one of the integration boundaries. While these transformations improve the numerical treatment of localized peaks, the nonuniformity of the exponential decay over the entire Feynman parameter domain and the resulting asymptotic behaviour of the radial integrand require a separate analysis.

The $S$ transformation combined with nonlinear transformations has been used for the numerical evaluation of multicentre molecular integrals \cite{Safouhi9,Safouhi10,Safouhi20,Safouhi17,Safouhi38,Safouhi55}. Subsequently, Lovrod and Safouhi \cite{Safouhi58} combined the $S$ transformation with double-exponential quadrature for four-centre two-electron Coulomb integrals. More recently, direct double-exponential (DE) quadrature (D-DE) and the $S$ transformation combined with Fourier-type DE quadrature (S-DE) were compared for the evaluation of complete three-centre Coulomb and hybrid integrals over ETFs \cite{Safouhi-IJQC-26}. In the latter work, a sufficient condition for the absolute convergence of a radial moment expansion was also established.

In recent years, there has been renewed interest in the accurate and efficient evaluation of molecular integrals over ETFs \cite{Dang-Wilson-Zimmerman-43-1680-22,Yu-Si-Zhou-123-e27128-23,Ruiz-25,Stark-Meier-Hatch-Kammeraad-Dang-Zimmerman-47-e70291-26,Kaur-Chen-Luhana-Silberman-Ewert-Bunger-Segal-Greif-47-e70472-26,Chen-Silberman-Segal-Greif-26}. These developments, combined with advances in computing technologies, open up new possibilities for the development of a comprehensive electronic-structure software package based on ETFs. Such a package requires rigorous mathematical formulations and accurate, stable and efficient numerical algorithms.

The Fourier representation of four-centre electron-repulsion integrals involves two Feynman parameters and a semi-infinite radial integral containing a spherical Bessel function. We investigate the effect of the Feynman parameters on the asymptotic behaviour of the radial integrand and the consequences for its numerical evaluation. We consider both the original radial integral involving a spherical Bessel function and its $S$-transformed sine representation. We show that the exponential damping of the radial integrand is nonuniform over the Feynman parameter domain. The analysis of the arguments of the modified Bessel functions leads to endpoint layers of width $O(x^{-2})$ and to algebraic estimates for the corner contributions after integration with respect to both Feynman parameters.

The numerical difficulties associated with small frequencies were addressed in earlier work by Berlu and Safouhi \cite{Safouhi20}, where numerical tests and frequency-dependent subdivisions of the quadrature intervals were introduced. The limiting behaviour as the frequency tends to zero was examined, and the inclusion of higher-order terms in the power series expansion of the spherical Bessel function of order zero was suggested to improve the numerical accuracy.

For the four-centre molecular indices, we prove that, at fixed interior Feynman parameters, the moment series converges absolutely if and only if the frequency does not exceed the exponential decay rate. The magnitude of the first omitted term bounds the absolute truncation error. The two-parameter corner analysis identifies where the ratio of the frequency to the decay rate tends to zero and where it grows as the order of the outer quadrature increases, for both ordinary and sine-squared Gauss--Legendre grids. It also shows how the angular factor can eliminate the leading corner contribution. Finally, we show that, at fixed interior Feynman parameters and for positive orders of the spherical Bessel function, the cancellation factor of the $S$-transformed integral diverges algebraically as the frequency tends to zero, with an exponent depending on the order of the spherical Bessel function, while that of the original integral tends to one. This explains why the moment expansion is particularly effective in the small-frequency regime.

The boundary estimates and the moment expansion apply to other quadrature methods that use the same Fourier representation.

An important advantage of the $S$ transformation is that it replaces the spherical Bessel function by a sine function whose zeros are equally spaced. This allows the use of Fourier-type DE quadrature, which can substantially reduce the number of quadrature nodes required for the evaluation of highly oscillatory integrals. However, the evaluation of the transformed amplitude requires successive derivatives of products of modified Bessel functions and can be computationally expensive. To reduce this computational cost, we use finite representations of half-integer Macdonald functions and analytic recurrence relations. Intermediate quantities common to several terms are evaluated only once. The same finite representations allow us to evaluate the contributions of several moments simultaneously by means of a single nonoscillatory quadrature.

Numerical results are presented for radial integrals and complete four-centre electron-repulsion integrals over STFs. The effects of radial quadrature nodes near the origin, the order of the outer quadrature and the transformations used for the Feynman parameter integrations are investigated. The numerical accuracy of D-DE and S-DE and the number of radial quadrature nodes required for their evaluation are examined. For the six molecular benchmarks involving acetylene, borane, methane and sulfur hexafluoride, the relative errors with respect to the reference values are of order $10^{-13}$ or smaller. The nearly coplanar and overlapping molecular geometries illustrate the applicability of the moment expansion when the frequency becomes small or vanishes within the Feynman parameter domain.

\section{Definitions and general properties}

Let $O$ be a fixed origin and $A$, $B$, $C$, and $D$ the four centres, with position vectors $\vv{OA}$, $\vv{OB}$, $\vv{OC}$, and $\vv{OD}$. The two electron positions relative to $O$ are $\vv{r}$ and $\vv{r}'$. We consider the four-centre electron-repulsion integral over $B$ functions:
\begin{equation}
\begin{aligned}
\mathcal J_{n_1\ell_1m_1,n_3\ell_3m_3}^{n_2\ell_2m_2,n_4\ell_4m_4}
={}&\int_{\mathbb R^3}\!\int_{\mathbb R^3}
\bigl[B_{n_1,\ell_1}^{m_1}(\zeta_1,\vv{r}-\vv{OA})\bigr]^*
 B_{n_2,\ell_2}^{m_2}(\zeta_2,\vv{r}-\vv{OB})\\
&\quad\times \frac{1}{|\vv{r}-\vv{r}'|}\,
\bigl[B_{n_3,\ell_3}^{m_3}(\zeta_3,\vv{r}'-\vv{OC})\bigr]^*
 B_{n_4,\ell_4}^{m_4}(\zeta_4,\vv{r}'-\vv{OD})\,
 d\vv{r}\,d\vv{r}'.
\end{aligned}
\label{EQ:BFourCentreInt}
\end{equation}

The $B$ functions introduced by Filter and Steinborn \cite{Filter-Steinborn-18-1-78} and used in the Fourier-transform treatment of multicentre integrals \cite{Grotendorst-Steinborn-38-3857-88} are defined by:
\begin{equation}
B^m_{n,\ell}(\zeta,\vv{r})=
\frac{(\zeta r)^\ell}{2^{n+\ell}(n+\ell)!}
\widehat k_{n-\frac12}(\zeta r)
Y_\ell^m(\widehat{\vv{r}}),
\label{EQ:BFunction}
\end{equation}
where $\zeta>0$ is the orbital exponent, $r=|\vv{r}|$, and $\widehat{\vv{r}}=\vv{r}/r$ denotes the unit vector in the direction of $\vv{r}$ for $r>0$. The radial index $n$, orbital angular momentum quantum number $\ell$ and magnetic quantum number $m$ satisfy $n=1,2,\ldots$, $\ell=0,1,2,\ldots$ and $m=-\ell,-\ell+1,\ldots,\ell$.

The complex spherical harmonics $Y_\ell^m$ are defined in the Condon--Shortley convention \cite{DLMF-26} and the reduced modified Bessel function is defined by \cite{DLMF-26}:
\begin{equation}
\widehat k_\nu(z)=\left(\frac{2}{\pi}\right)^{1/2}z^\nu K_\nu(z),
\label{EQ:ReducedBessel}
\end{equation}
where $K_\nu$ is the modified Bessel function of the second kind, also known as the Macdonald function. For the positive half-integer orders considered in this work, $\widehat k_\nu$ can be expressed as the product of an exponential function and a polynomial \cite{DLMF-26}.

The spherical Bessel function $j_\lambda$ satisfies the following identity \cite{DLMF-26}:
\begin{equation}
j_\lambda(x)=(-x)^\lambda
\left(\frac{d}{x dx}\right)^\lambda
\left(\frac{\sin x}{x}\right)
\quad \text{for } \quad \lambda=0,1,2,\ldots.
\label{EQ:SphericalBesselDifferentiation}
\end{equation}

For small arguments, we have the expansion \cite{DLMF-26}:
\begin{equation}
j_\lambda(z)=\frac{z^\lambda}{(2\lambda+1)!!}
\left[1-\frac{z^2}{2(2\lambda+3)}+O(z^4)\right].
\label{EQ:SphericalBesselSmallZ}
\end{equation}

The angular integrations involve Gaunt coefficients, which are defined here by \cite{DLMF-26}:
\begin{equation}
\mathcal G(\ell_1m_1;\ell_2m_2;LM)
=\int_{S^2}[Y_{\ell_1}^{m_1}(\Omega)]^*
Y_{\ell_2}^{m_2}(\Omega)Y_L^M(\Omega)\,d\Omega.
\label{EQ:GauntDefinition}
\end{equation}

The Gaunt coefficient vanishes unless the following conditions are satisfied:
\begin{equation}
|\ell_1-\ell_2|\le L\le\ell_1+\ell_2,
\quad -m_1+m_2+M=0
\quad \text{and} \quad \ell_1+\ell_2+L\ \text{even}.
\label{EQ:GauntSelection}
\end{equation}

A normalized Slater-type function (STF), with principal quantum number $n\geq1$, $0\leq\ell\leq n-1$ and $-\ell\leq m\leq\ell$, is defined by \cite{Slater-36-57-30}:
\begin{equation}
\chi_{n\ell}^{m}(\zeta,\vv{r})
=\sqrt{\frac{(2\zeta)^{2n+1}}{(2n)!}}\,
r^{n-1}e^{-\zeta r}Y_\ell^m(\widehat{\vv{r}}).
\label{EQ:STFDefinition}
\end{equation}

The normalized STF in \eqref{EQ:STFDefinition} can be expressed as a finite linear combination of $B$ functions \cite{Filter-Steinborn-18-1-78, Trivedi-Steinborn-27-670-83}:
\begin{equation}
\begin{aligned}
\chi_{n\ell}^{m}(\zeta,\vv{r})
={}&\zeta^{1-n}\sqrt{\frac{(2\zeta)^{2n+1}}{(2n)!}}
\sum_{p=\lceil(n-\ell)/2\rceil}^{n-\ell}
\frac{(n-\ell)! (-1)^{n-\ell-p}2^{2p+2\ell-n}(\ell+p)!}
{(2p-n+\ell)!(n-\ell-p)!}
B_{p,\ell}^{m}(\zeta,\vv{r}).
\end{aligned}
\label{EQ:STFBExpansion}
\end{equation}

Using expansion \eqref{EQ:STFBExpansion} for each of the four orbitals, we express the four-centre electron-repulsion integrals over STFs as finite linear combinations of the corresponding integrals over $B$ functions defined in \eqref{EQ:BFourCentreInt}.

\section{Analytic development of four-centre integrals and \texorpdfstring{\\}{ }double-exponential quadrature}\label{SEC:AnalyticDevelopment}

We choose centre $A$ as the origin of the coordinate system and introduce the following vectors:
\begin{equation}
\begin{aligned}
\vv{r}_1&=\vv{r}-\vv{OA}, \;\; \vv{r}_2=\vv{r}'-\vv{OA},  \;\;   \vv{R}_{21}=\vv{OB}-\vv{OA} ,  \;\;  \vv{R}_{31}=\vv{OC}-\vv{OA}  \;\;  \textrm{and}  \;\;  \vv{R}_{41}=\vv{OD}-\vv{OA}.
\end{aligned}
\label{EQ:TranslationAOrigin}
\end{equation}
The remaining pair vectors satisfy $\vv{R}_{14}=-\vv{R}_{41}$ and $\vv{R}_{34}=\vv{R}_{31}-\vv{R}_{41}=-\vv{R}_{43}$, with $R_{ij}=|\vv{R}_{ij}|$.

With these definitions, the integral in \eqref{EQ:BFourCentreInt} becomes:
\begin{equation}
\begin{aligned}
\mathcal J_{n_1\ell_1m_1,n_3\ell_3m_3}^{n_2\ell_2m_2,n_4\ell_4m_4}
={}&\int_{\mathbb R^3}\!\int_{\mathbb R^3}
\bigl[B_{n_1,\ell_1}^{m_1}(\zeta_1,\vv{r}_1)\bigr]^*
 B_{n_2,\ell_2}^{m_2}(\zeta_2,\vv{r}_1-\vv{R}_{21})\\
&\quad\times\frac{1}{|\vv{r}_1-\vv{r}_2|}\,
\bigl[B_{n_3,\ell_3}^{m_3}(\zeta_3,\vv{r}_2-\vv{R}_{31})\bigr]^*
 B_{n_4,\ell_4}^{m_4}(\zeta_4,\vv{r}_2-\vv{R}_{41})\,
 d\vv{r}_1\,d\vv{r}_2.
\end{aligned}
\label{EQ:FourCentreTranslated}
\end{equation}

Using the Fourier-transform formalism, $\mathcal J_{n_1\ell_1m_1,n_3\ell_3m_3}^{n_2\ell_2m_2,n_4\ell_4m_4}$ can be expressed as \cite{Trivedi-Steinborn-27-670-83,Grotendorst-Steinborn-38-3857-88}:
\begin{align}
\mathcal J_{n_1\ell_1m_1,n_3\ell_3m_3}^{n_2\ell_2m_2,n_4\ell_4m_4}
={}&\frac{2}{\pi}(-1)^{\ell_2+\ell_3}(4\pi)^6
\frac{(2\ell_1+1)!!(2\ell_2+1)!!
(n_1+\ell_1+n_2+\ell_2+1)!}
{(n_1+\ell_1)!(n_2+\ell_2)!}
\notag\\
& \hskip-2.5cm \times
\frac{(2\ell_3+1)!!(2\ell_4+1)!!
(n_3+\ell_3+n_4+\ell_4+1)!}
{(n_3+\ell_3)!(n_4+\ell_4)!}
\prod_{i=1}^{4}\zeta_i^{2n_i+\ell_i-1}
\notag\\
& \hskip-2.5cm \times
\sum_{\ell'_1=0}^{\ell_1}
\sum_{m'_1=-\ell'_1}^{\ell'_1}
\sum_{\ell'_2=0}^{\ell_2}
\sum_{m'_2=-\ell'_2}^{\ell'_2}
\sum_{\ell'_3=0}^{\ell_3}
\sum_{m'_3=-\ell'_3}^{\ell'_3}
\sum_{\ell'_4=0}^{\ell_4}
\sum_{m'_4=-\ell'_4}^{\ell'_4}
\notag\\
& \hskip-2.5cm \times
\sum_{L_{12}=|\ell'_1-\ell'_2|,\,2}^{\ell'_1+\ell'_2}
\sum_{\Lambda_{12}
=\left|(\ell_1-\ell'_1)-(\ell_2-\ell'_2)\right|,\,2}
^{(\ell_1-\ell'_1)+(\ell_2-\ell'_2)}
\sum_{L_{34}=|\ell'_3-\ell'_4|,\,2}^{\ell'_3+\ell'_4}
\sum_{\Lambda_{34}
=\left|(\ell_3-\ell'_3)-(\ell_4-\ell'_4)\right|,\,2}
^{(\ell_3-\ell'_3)+(\ell_4-\ell'_4)}
\sum_{j_{12}=0}^{\Delta_{12}}
\sum_{j_{34}=0}^{\Delta_{34}}
\notag\\
& \hskip-2.5cm \times
\frac{(-1)^{\ell_1-\ell'_1}
i^{L_{12}+\ell_1+\ell_2}
(-1)^{(\ell'_1+\ell'_2+L_{12})/2}}
{(2\ell'_1+1)!!
\bigl[2(\ell_1-\ell'_1)+1\bigr]!!
(2\ell'_2+1)!!
\bigl[2(\ell_2-\ell'_2)+1\bigr]!!}
\notag\\
& \hskip-2.5cm \times
\mathcal G\!\left(
\ell_1m_1;
\ell'_1m'_1;
(\ell_1-\ell'_1)\mu_1
\right)
\mathcal G\!\left(
\ell_2m_2;
\ell'_2m'_2;
(\ell_2-\ell'_2)\mu_2
\right)
\; \mathcal G\!\left(
\ell'_2m'_2;
\ell'_1m'_1;
L_{12}(m'_2-m'_1)
\right)
\notag\\
& \hskip-2.5cm \times
\mathcal G\!\left(
(\ell_2-\ell'_2)\mu_2;
(\ell_1-\ell'_1)\mu_1;
\Lambda_{12}(\mu_2-\mu_1)
\right)
R_{21}^{L_{12}}
Y_{L_{12}}^{m'_2-m'_1}(\widehat{\vv{R}}_{21})
\notag\\
& \hskip-2.5cm \times
(-1)^{\sigma_{43}}
\Bigg[
\frac{(-1)^{\ell_4-\ell'_4}
i^{L_{34}+\ell_3+\ell_4}
(-1)^{(\ell'_3+\ell'_4+L_{34})/2}}
{(2\ell'_3+1)!!
\bigl[2(\ell_3-\ell'_3)+1\bigr]!!
(2\ell'_4+1)!!
\bigl[2(\ell_4-\ell'_4)+1\bigr]!!}
\notag\\
& \hskip-0.75cm \times
\mathcal G\!\left(
\ell_3m_3;
\ell'_3m'_3;
(\ell_3-\ell'_3)\mu_3
\right)
\mathcal G\!\left(
\ell_4m_4;
\ell'_4m'_4;
(\ell_4-\ell'_4)\mu_4
\right)
\mathcal G\!\left(
\ell'_3m'_3;
\ell'_4m'_4;
L_{34}(m'_3-m'_4)
\right)
\notag\\
& \hskip-0.75cm \times
\mathcal G\!\left(
(\ell_3-\ell'_3)\mu_3;
(\ell_4-\ell'_4)\mu_4;
\Lambda_{34}\sigma_{43}
\right)
R_{34}^{L_{34}}
Y_{L_{34}}^{m'_3-m'_4}(\widehat{\vv{R}}_{34})
\Bigg]^*
\notag\\
& \hskip-2.5cm \times
\frac{(-1)^{j_{12}}
\binom{\Delta_{12}}{j_{12}}\,(-1)^{j_{34}}
\binom{\Delta_{34}}{j_{34}}}
{2^{n_1+n_2+\ell_1+\ell_2-j_{12}+n_3+n_4+\ell_3+\ell_4-j_{34}+2}
(n_1+n_2+\ell_1+\ell_2-j_{12}+1)!\,(n_3+n_4+\ell_3+\ell_4-j_{34}+1)!}
\notag\\
& \hskip-2.5cm \times
\sum_{\lambda=|\Lambda_{12}-\Lambda_{34}|,\,2}
^{\Lambda_{12}+\Lambda_{34}}
(-i)^\lambda
\mathcal G\!\left(
\lambda m_\lambda;
\Lambda_{12}\sigma_{12};
\Lambda_{34}(-\sigma_{43})
\right)
\notag\\
& \hskip-2.5cm \times
\int_0^1
s^{n_2+\ell_2+\ell_1-\ell'_1}
(1-s)^{n_1+\ell_1+\ell_2-\ell'_2}
\int_0^1
t^{n_3+\ell_3+\ell_4-\ell'_4}
(1-t)^{n_4+\ell_4+\ell_3-\ell'_3}\,Y_\lambda^{m_\lambda}(\widehat{\vv{v}})
\notag\\
& \times \Bigg[ \int_0^\infty x^{n_x}j_\lambda(v x)
\frac{\widehat k_{\nu_{12}}[R_{21}\gamma_{12}(s,x)]}{\gamma_{12}(s,x)^{n_{\gamma,12}}}
\frac{\widehat k_{\nu_{34}}[R_{34}\gamma_{34}(t,x)]}{\gamma_{34}(t,x)^{n_{\gamma,34}}}\,dx \Bigg]\,dt\,ds,
\label{EQ:CompleteMolecular}
\end{align}
with:
\begin{align}
\mu_i &=m_i-m'_i \quad \text{for } \quad i=1,2,3,4\nonumber\\
\sigma_{12}&=\mu_2-\mu_1,\quad\sigma_{43}=\mu_3-\mu_4,\quad m_\lambda=\sigma_{12}-\sigma_{43}\nonumber\\
n_x&=(\ell_1-\ell'_1)+(\ell_2-\ell'_2)+(\ell_3-\ell'_3)+(\ell_4-\ell'_4)\nonumber\\
\nu_{12}&=n_1+n_2+\ell_1+\ell_2-L_{12}-j_{12}+\tfrac12\nonumber\\
\nu_{34}&=n_3+n_4+\ell_3+\ell_4-L_{34}-j_{34}+\tfrac12,\nonumber\\
n_{\gamma,12}&=2(n_1+\ell_1+n_2+\ell_2)-(\ell'_1+\ell'_2)-L_{12}+1\nonumber\\
n_{\gamma,34}&=2(n_3+\ell_3+n_4+\ell_4)-(\ell'_3+\ell'_4)-L_{34}+1\nonumber\\
\Delta_{12}&=\frac{\ell'_1+\ell'_2-L_{12}}{2}\quad \text{and} \quad \Delta_{34}=\frac{\ell'_3+\ell'_4-L_{34}}{2}\nonumber\\
\vv{v}(s,t) &=\vv{R}_{14}+(1-s)\vv{R}_{21}-(1-t)\vv{R}_{34}  \quad \text{and} \quad v(s,t) =|\vv{v}(s,t)| \nonumber\\
\gamma_{12}^2(s,x)&=(1-s)\zeta_1^2+s\zeta_2^2+s(1-s)x^2\quad \text{and} \quad
\gamma_{34}^2(t,x)=(1-t)\zeta_4^2+t\zeta_3^2+t(1-t)x^2.
\label{EQ:FourCentreIndices}
\end{align}

The notation ``$,2$'' in the summation limits indicates increments of two.

For simplicity, we write $v=v(s,t)$ below.

The semi-infinite radial integral in \eqref{EQ:CompleteMolecular} is given by:
\begin{equation}
\mathcal J_{\lambda}(s,t)=\int_0^\infty x^{n_x}j_\lambda(v x)
\frac{\widehat k_{\nu_{12}}[R_{21}\gamma_{12}(s,x)]}{\gamma_{12}(s,x)^{n_{\gamma,12}}}
\frac{\widehat k_{\nu_{34}}[R_{34}\gamma_{34}(t,x)]}{\gamma_{34}(t,x)^{n_{\gamma,34}}}\,dx.
\label{EQ:J}
\end{equation}

For fixed values of the Feynman parameters $s$ and $t$, we consider two methods for the numerical evaluation of \eqref{EQ:J}, namely D-DE and S-DE. We denote the nonoscillatory part of the integrand by:
\begin{equation}
A_\lambda(s,t;x)=x^{n_x}
\frac{\widehat k_{\nu_{12}}[R_{21}\gamma_{12}(s,x)]}{\gamma_{12}(s,x)^{n_{\gamma,12}}}
\frac{\widehat k_{\nu_{34}}[R_{34}\gamma_{34}(t,x)]}{\gamma_{34}(t,x)^{n_{\gamma,34}}}.
\label{EQ:RadialAmplitude}
\end{equation}

For the D-DE quadrature, we use the transformation \cite{Takahasi-Mori-9-721-74,Mori-41-897-05}:
\begin{equation}
\phi_E(\tau)=\exp(\tau-e^{-\tau})
\quad \text{with} \quad
\phi_E'(\tau)=(1+e^{-\tau})\phi_E(\tau).
\label{EQ:DirectDEMap}
\end{equation}

With the change of variable $x=\phi_E(\tau)$, integral \eqref{EQ:J} becomes:
\begin{equation}
\mathcal J_{\lambda}(s,t)=\int_{-\infty}^{\infty}
A_\lambda(s,t;\phi_E(\tau))
j_\lambda(v\phi_E(\tau))\phi_E'(\tau)\,d\tau.
\label{EQ:DirectDEIntegral}
\end{equation}

Applying the trapezoidal rule, we obtain:
\begin{equation}
\mathcal J_{\lambda,h}^{(N_-,N_+)}(s,t)
=h\sum_{n=-N_-}^{N_+}
A_\lambda(s,t;x_n)j_\lambda(v x_n)\phi_E'(nh)
\quad \text{with} \quad x_n=\phi_E(nh).
\label{EQ:DirectSum}
\end{equation}

The convergence of the quadrature is examined numerically with respect to the step size $h$ and the truncation indices $N_-$ and $N_+$. The number of quadrature nodes is $N_-+N_++1$.

The $S$ transformation \cite{Safouhi10} is based on the identity \eqref{EQ:SphericalBesselDifferentiation} and successive applications of weighted integration by parts (WIBP) with respect to $x dx$. It transforms integrals involving spherical Bessel functions into Fourier sine integrals by transferring the derivatives $\left(\frac{d}{x dx}\right)^\lambda$ to the nonoscillatory part of the integrand. The equally spaced zeros of the sine function allow the use of efficient quadrature methods for Fourier integrals \cite{Safouhi11, Safouhi20}.

We write the product of the two modified Bessel factors as:
\begin{equation}
F(s,t;x)=
\frac{\widehat k_{\nu_{12}}[R_{21}\gamma_{12}(s,x)]}{\gamma_{12}(s,x)^{n_{\gamma,12}}}
\frac{\widehat k_{\nu_{34}}[R_{34}\gamma_{34}(t,x)]}{\gamma_{34}(t,x)^{n_{\gamma,34}}}.
\label{EQ:SProductOperator}
\end{equation}

Using identity \eqref{EQ:SphericalBesselDifferentiation} and successive applications of WIBP, we obtain the transformed amplitude:
\begin{equation}
G_\lambda(s,t;x)=
\left(\frac{d}{x dx}\right)^\lambda
\!\left[x^{n_x+\lambda-1}F(s,t;x)\right].
\label{EQ:STransformedAmplitude}
\end{equation}

The angular-momentum coupling conditions in \eqref{EQ:CompleteMolecular} imply that $n_x\geq\lambda$ and that $n_x$ and $\lambda$ have the same parity. Consequently:
\begin{equation}
n_x-\lambda\in2\mathbb{Z}_{\geq0}.
\label{EQ:AngularParity}
\end{equation}

The exponents $\zeta_i$, $i=1,\ldots,4$, are positive, and we assume that $R_{21}\neq0$ and $R_{34}\neq0$. For fixed $s,t\in(0,1)$, $F(s,t;x)$ is analytic in $x^2$ near the origin and decreases exponentially as $x\to\infty$. The boundary terms in the successive applications of WIBP, for $\lambda\geq1$, are products of the form:
\begin{equation}
\left(\frac{d}{x dx}\right)^j\bigl[x^{n_x+\lambda-1}F(s,t;x)\bigr]\,\left(\frac{d}{x dx}\right)^{\lambda-1-j}\left[\frac{\sin(vx)}{x}\right],\quad j=0,\ldots,\lambda-1.
\label{EQ:WIBPBoundaryTerms}
\end{equation}
The first factor is $O(x^{n_x+\lambda-1-2j})$ near the origin. Since $n_x\geq\lambda$, the exponent is at least $n_x-\lambda+1\geq1$. The second factor is bounded there, by analyticity of $\sin(vx)/x$ in $x^2$. At infinity, the derivatives of the Macdonald factors retain exponential decay, whereas the derivatives of the sine factor are bounded. Hence all boundary terms vanish.

To examine the behaviour of the transformed amplitude near the origin, we use:
\begin{equation}
F(s,t;x)=F(s,t;0)+O(x^2)
\quad \text{as} \quad x\to0.
\end{equation}

Using \eqref{EQ:STransformedAmplitude} and differentiating the Taylor expansion of $x^{n_x+\lambda-1}F(s,t;x)$ termwise, we obtain:
\begin{equation}
G_\lambda(s,t;x)=\frac{(n_x+\lambda-1)!!}{(n_x-\lambda-1)!!}F(s,t;0)x^{n_x-\lambda-1}+O(x^{n_x-\lambda+1})
\quad \text{as} \quad x\to0,
\label{EQ:TransformedOriginGeneral}
\end{equation}
with the convention $(-1)!!=1$.

When $n_x>\lambda$, the parity condition in \eqref{EQ:AngularParity} implies that $n_x-\lambda\geq2$, and hence $G_\lambda(s,t;x)$ vanishes as $x\to0$. For $n_x=\lambda$, however, \eqref{EQ:TransformedOriginGeneral} gives:
\begin{equation}
G_\lambda(s,t;x)=\frac{(2\lambda-1)!!}{x}F(s,t;0)+O(x)
\quad \text{as} \quad x\to0.
\end{equation}

Since:
\begin{equation}
\sin(vx)=vx+O(x^3) \quad \text{as} \quad x\to0,
\end{equation}
it follows, for $n_x=\lambda$, that:
\begin{equation}
\lim_{x\to0}G_\lambda(s,t;x)\sin(vx)=v(2\lambda-1)!!F(s,t;0).
\end{equation}

Thus, although $G_\lambda$ is singular at the origin when $n_x=\lambda$, the transformed integrand has a finite limit. For $n_x>\lambda$, this limit is zero. These properties are taken into account in the numerical evaluation of the transformed integrand near the origin.

For $v>0$, the radial integral $\mathcal J_\lambda(s,t)$ can be written as:
\begin{equation}
\mathcal J_{\lambda}(s,t) =\frac{1}{v^{\lambda+1}}\int_0^\infty G_\lambda(s,t;x)\sin(vx)\,dx.
\label{EQ:SForm}
\end{equation}

For the numerical evaluation of the $S$-transformed integral, we use the double-exponential transformation proposed by Ooura and Mori for Fourier integrals \cite{Ooura-Mori-112-229-99}:
\begin{equation}
x=\frac{\mathcal M}{v}\phi_2(\tau;\mathcal M)
\quad \text{with} \quad
h=\frac{\pi}{\mathcal M},
\label{EQ:OouraRobustScale}
\end{equation}
where:
\begin{align}
\phi_2(\tau;\mathcal M)
&=\frac{\tau}{1-\exp\{-2\tau-\alpha_{\mathcal M}(1-e^{-\tau})-\tfrac14(e^\tau-1)\}},\notag\\
\alpha_{\mathcal M}
&=\frac{1}{4\sqrt{1+\mathcal M\log(1+\mathcal M)/(4\pi)}}.
\label{EQ:OouraRobustMap}
\end{align}

At $\tau=0$, write $b=2+\alpha_{\mathcal M}+1/4$. The continuous extensions are:
\begin{equation}
\phi_2(0;\mathcal M)=1/b \quad \textrm{and} \quad \phi_2'(0;\mathcal M)=1/2+(\alpha_{\mathcal M}-1/4)/(2b^2).
\end{equation}

For $v>0$, applying the trapezoidal rule after the change of variable \eqref{EQ:OouraRobustScale} gives:
\begin{equation}
\mathcal J_{\lambda,\mathcal M}^{(N_-,N_+)}(s,t)=
\frac{h\mathcal M}{v^{\lambda+2}}
\sum_{k=-N_-}^{N_+}\phi_2'(kh;\mathcal M)
G_\lambda\!\left(s,t;\frac{\mathcal M}{v}\phi_2(kh;\mathcal M)\right)
\sin\!\left(\mathcal M\phi_2(kh;\mathcal M)\right). 
\label{EQ:OouraFiniteSum}
\end{equation}

To avoid the numerical evaluation of singular terms near the origin, we compute $xG_\lambda(s,t;x)$ rather than $G_\lambda(s,t;x)$. Introducing the variable $y=x^2$, we have:
\begin{equation}
\frac{d}{x\,dx}=2\frac{d}{dy} \quad \Longrightarrow \quad G_\lambda(s,t;\sqrt y)=2^\lambda\frac{d^\lambda}{dy^\lambda}\left[y^{(n_x+\lambda-1)/2}F(s,t;\sqrt y)\right].
\label{EQ:TransformedAmplitudeY}
\end{equation}

Applying the Leibniz rule gives terms involving powers of the form:
\begin{equation}
y^{(n_x+\lambda-1)/2-j}
=x^{n_x+\lambda-1-2j}
\quad \text{for} \quad j=0,1,\ldots,\lambda.
\end{equation}

Multiplication by $x$ gives the powers $x^{n_x+\lambda-2j}$. Since $n_x\geq\lambda$, we have:
\begin{equation}
n_x+\lambda-2j\geq n_x-\lambda\geq0.
\end{equation}

By \eqref{EQ:AngularParity}, all the resulting powers of $x$ are nonnegative even integers. For the numerical evaluation of the transformed integrand, we use the identity:
\begin{equation}
G_\lambda(s,t;x)\sin(vx)
=v\bigl[xG_\lambda(s,t;x)\bigr]\mathrm{sinc}(vx),
\end{equation}
where:
\begin{equation}
\mathrm{sinc}(z)=
\left\{
  \begin{array}{lll}
    \dfrac{\sin z}{z} & \quad \text{for} \quad & z\neq0\\[1ex]
     1  & \quad \text{for} \quad &  z=0.
  \end{array}
\right.
\end{equation}

This formulation avoids the evaluation of singular terms and allows us to retain the contributions of all quadrature nodes near the origin without imposing a lower cutoff on $x$.

For the radial integrals considered in Table~\ref{TAB:RadialSDE}, omitting the S-DE quadrature nodes satisfying $x\leq10^{-12}$ leads to relative differences of order $10^{-13}$. The regularized formulation allows the contributions of these nodes to be retained without explicitly evaluating the singular terms in $G_\lambda(s,t;x)$.
\clearpage

The D-DE method retains the spherical Bessel function, whose positive zeros are only asymptotically equally spaced, and uses the step size $h$ in \eqref{EQ:DirectSum}. The S-DE method uses the sine representation, with equally spaced zeros, and the parameter $\mathcal M$ in \eqref{EQ:OouraFiniteSum}.

\begin{figure}[!htbp]
\centering
\includegraphics[width=0.9\linewidth]{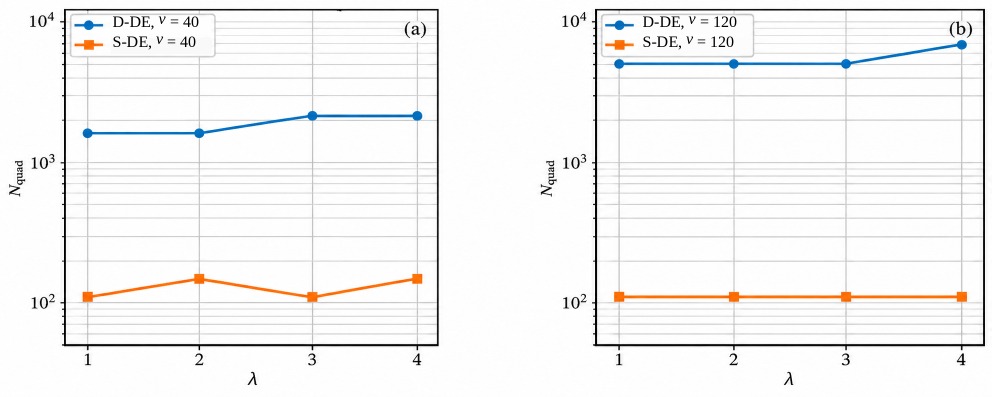}
\caption{\footnotesize Minimum nominal number of radial quadrature nodes $2N+1$ required to achieve a relative error not exceeding $10^{-10}$, with $s=t=1/2$, $R_{21}=R_{34}=1$, $(\zeta_i)=(1,1.2,1.3,1.1)$, $n_x=\lambda$, $(\nu_{12},n_{\gamma,12})=(5/2+\lambda,5+2\lambda)$ and $(\nu_{34},n_{\gamma,34})=(5/2,5)$. Here $N=\operatorname{round}(8/h)$ for D-DE and $N=\operatorname{round}(4.6\mathcal M)$ for S-DE.}
\label{FIG:DirectSDEComparison}
\end{figure}

Figure~\ref{FIG:DirectSDEComparison} illustrates the reduction in the number of radial quadrature nodes achieved using S-DE compared with D-DE at the same prescribed relative accuracy.

For fixed $s,t\in(0,1)$, we define the exponential decay rate $a(s,t)$ and the ratio $\rho(s,t)$ of the frequency to the decay rate by:
\begin{equation}
a(s,t)=R_{21}\sqrt{s(1-s)}+R_{34}\sqrt{t(1-t)}
\quad \text{and} \quad
\rho(s,t)=\frac{v(s,t)}{a(s,t)}
\quad \text{with} \quad a(s,t)>0.
\label{EQ:Rho4}
\end{equation}

\section{Asymptotic analysis of Feynman boundary contributions}\label{SEC:AsymptoticAnalysis}

We investigate the asymptotic behaviour of the radial integrand and the effect of the Feynman parameters on its decay as $x\to\infty$. For fixed $s,t\in(0,1)$, we have the following expansions as $x\to\infty$:
\begin{align}
\gamma_{12}(s,x)
&=x\sqrt{s(1-s)}
+\frac{(1-s)\zeta_1^2+s\zeta_2^2}{2x\sqrt{s(1-s)}}
+O(x^{-3}),\label{EQ:Gamma12LargeX}\\
\gamma_{34}(t,x)
&=x\sqrt{t(1-t)}
+\frac{(1-t)\zeta_4^2+t\zeta_3^2}{2x\sqrt{t(1-t)}}
+O(x^{-3}).
\label{EQ:Gamma34LargeX}
\end{align}

These expansions are not uniform over $[0,1]^2$, since their coefficients become singular as $s$ or $t$ approaches 0 or 1.
The reduced Macdonald function has the large-argument expansion:
\begin{equation}
\widehat k_\nu(z)
=z^{\nu-1/2}e^{-z}
\left[1+\frac{4\nu^2-1}{8z}+O(z^{-2})\right]
\quad
\text{as} \quad z\to+\infty.
\label{EQ:KHatLargeZ}
\end{equation}

Substituting \eqref{EQ:Gamma12LargeX} into \eqref{EQ:KHatLargeZ}, we obtain:
\begin{align}
\frac{\widehat k_{\nu_{12}}[R_{21}\gamma_{12}(s,x)]}
{\gamma_{12}(s,x)^{n_{\gamma,12}}}
&=
R_{21}^{\nu_{12}-1/2}
[s(1-s)]^{(\nu_{12}-n_{\gamma,12}-1/2)/2}
x^{\nu_{12}-n_{\gamma,12}-1/2}
e^{-R_{21}x\sqrt{s(1-s)}}
\notag\\
&\times
\left[
1+\frac{1}{x\sqrt{s(1-s)}}
\left(
\frac{4\nu_{12}^2-1}{8R_{21}}
-\frac{R_{21}}{2}
\bigl((1-s)\zeta_1^2+s\zeta_2^2\bigr)
\right)
+O(x^{-2})
\right].
\label{EQ:Pair12Asymptotic}
\end{align}

Similarly, using \eqref{EQ:Gamma34LargeX}, we obtain:
\begin{align}
\frac{\widehat k_{\nu_{34}}[R_{34}\gamma_{34}(t,x)]}
{\gamma_{34}(t,x)^{n_{\gamma,34}}}
&=
R_{34}^{\nu_{34}-1/2}
[t(1-t)]^{(\nu_{34}-n_{\gamma,34}-1/2)/2}
x^{\nu_{34}-n_{\gamma,34}-1/2}
e^{-R_{34}x\sqrt{t(1-t)}}
\notag\\
& \hskip -1.5cm \times
\left[
1+\frac{1}{x\sqrt{t(1-t)}}
\left(
\frac{4\nu_{34}^2-1}{8R_{34}}
-\frac{R_{34}}{2}
\bigl((1-t)\zeta_4^2+t\zeta_3^2\bigr)
\right)
+O(x^{-2})
\right]
\quad \text{as} \quad x\to\infty.
\label{EQ:Pair34Asymptotic}
\end{align}

Consequently, for fixed $s,t\in(0,1)$, the amplitude defined in \eqref{EQ:RadialAmplitude} satisfies:
\begin{equation}
A_\lambda(s,t;x)
=C(s,t)x^\kappa e^{-a(s,t)x}
\left[1+\frac{c_1(s,t)}{x}+O(x^{-2})\right]
\quad \text{as} \quad x\to\infty,
\label{EQ:AmplitudeFixedInterior}
\end{equation}
where:
\begin{align}
\kappa
&=-(n_1+n_2+n_3+n_4)-j_{12}-j_{34}-2,
\notag\\
C(s,t)
&=R_{21}^{\nu_{12}-1/2}R_{34}^{\nu_{34}-1/2}
[s(1-s)]^{(\nu_{12}-n_{\gamma,12}-1/2)/2}
[t(1-t)]^{(\nu_{34}-n_{\gamma,34}-1/2)/2},
\notag\\
c_1(s,t)
&=\frac{1}{\sqrt{s(1-s)}}
\left[
\frac{4\nu_{12}^2-1}{8R_{21}}
-\frac{R_{21}}{2}\bigl((1-s)\zeta_1^2+s\zeta_2^2\bigr)
\right]
\notag\\
&+\frac{1}{\sqrt{t(1-t)}}
\left[
\frac{4\nu_{34}^2-1}{8R_{34}}
-\frac{R_{34}}{2}\bigl((1-t)\zeta_4^2+t\zeta_3^2\bigr)
\right].
\label{EQ:FixedInteriorParameters}
\end{align}

For fixed $v=v(s,t)>0$, the spherical Bessel function satisfies:
\begin{equation}
j_\lambda(vx)
=\frac{1}{vx}\sin\!\left(vx-\frac{\lambda\pi}{2}\right)+O(x^{-2})
\quad
\text{as} \quad x\to\infty.
\label{EQ:JLargeX}
\end{equation}

Combining \eqref{EQ:AmplitudeFixedInterior} and \eqref{EQ:JLargeX}, we obtain the asymptotic expansion of the radial integrand:
\begin{equation}
A_\lambda(s,t;x)j_\lambda(vx)
=\frac{C(s,t)}{v}x^{\kappa-1}e^{-a(s,t)x}
\left[
\sin\!\left(vx-\frac{\lambda\pi}{2}\right)+O(x^{-1})
\right].
\label{EQ:DirectTail}
\end{equation}

\begin{figure}[!htbp]
\centering
\includegraphics[width=0.6\linewidth]{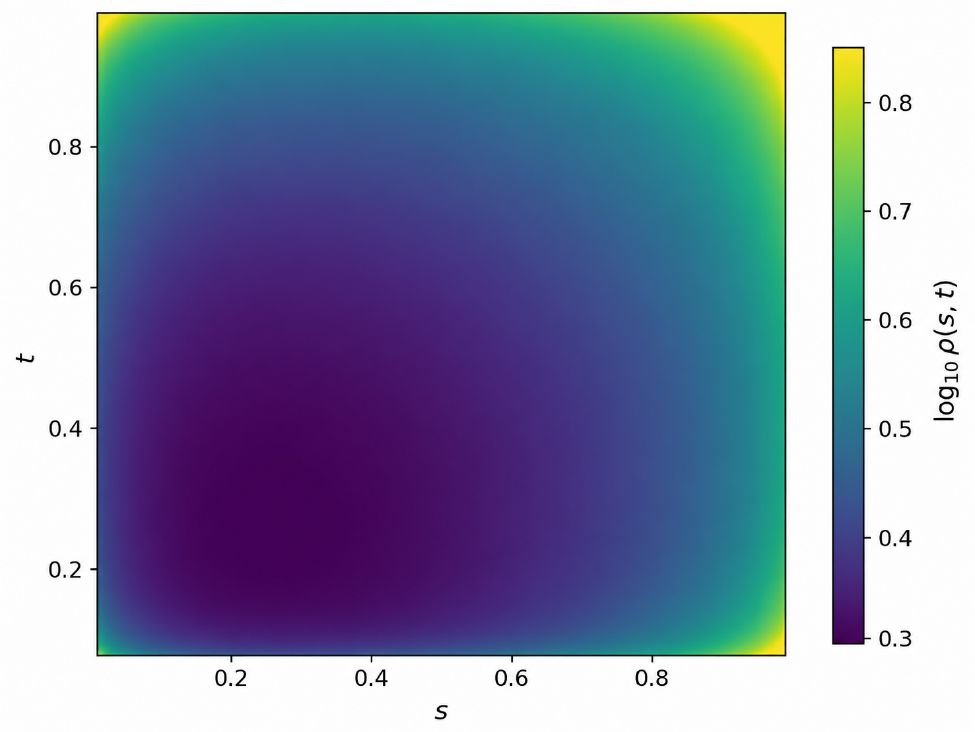}
\caption{\footnotesize Ratio $\rho(s,t)$ of the frequency to the exponential decay rate for the acetylene integral $\langle1s_A\,2s_B\mid2s_C\,1s_D\rangle$ (second entry in Table~\ref{TAB:RefinedOuter}). The colour map represents $\log_{10}\rho(s,t)$ on a uniform $201\times201$ grid over $[0.01,0.99]^2$. Values exceeding the upper limit of the colour scale are represented by the colour corresponding to that limit.}
\label{FIG:Rho4Map}
\end{figure}

The ratio $\rho(s,t)$ defined in \eqref{EQ:Rho4} measures the frequency of oscillation relative to the exponential decay rate $a(s,t)$ defined in \eqref{EQ:Rho4}. Over an interval of length $1/a(s,t)$, the sine function in \eqref{EQ:DirectTail} completes $\rho(s,t)/(2\pi)$ oscillations. This ratio is used in Table~\ref{TAB:RadialSDE} to characterize the radial integrals. Its variation over the Feynman parameter domain is illustrated in Figure~\ref{FIG:Rho4Map}.

For the linear acetylene geometry, Figure~\ref{FIG:Rho4Map} illustrates the behaviour of $\rho(s,t)$ when the frequency remains nonzero at all four corners of the Feynman parameter domain. The frequency and the exponential decay rate are given by:
\begin{equation}\begin{aligned}
v(s,t)&=2.281+2.002(s+t) \quad \textrm{and} \quad a(s,t)&=2.002\left[\sqrt{s(1-s)}+\sqrt{t(1-t)}\right].
\end{aligned}\label{EQ:C2H2RhoScales}
\end{equation}

As a single edge is approached, the other pair still supplies damping. At a corner, both damping contributions vanish, while the frequency remains positive. This accounts for the rise in $\rho$ towards the corners. At the Gauss--Legendre quadrature nodes nearest $(1,1)$, $\rho$ increases from 42.43 for a quadrature order of $N_{st}=32$ in each Feynman variable to 84.20 for $N_{st}=64$.

To examine the effect of the $S$ transformation on the asymptotic behaviour of the radial integrand, we use the following relation:
\begin{equation}
\left(\frac{d}{x dx}\right)^m
\left[x^p e^{-ax}\right]
=(-a)^m x^{p-m}e^{-ax}
\left[1+O(x^{-1})\right]
\quad\text{for}\quad a>0,\quad m\in\mathbb{Z}_{\geq0}.
\label{EQ:STailPreservation}
\end{equation}

Each application of the differential operator reduces the leading algebraic power of $x$ by one and introduces a factor $-a$, without changing the exponential factor $e^{-ax}$. Thus, the original and $S$-transformed radial integrands have the same exponential decay rate.

We now examine the behaviour of the radial integrand near the boundaries of the Feynman parameter domain, where the preceding asymptotic expansions are not uniform.

The powers of the Feynman parameters in \eqref{EQ:CompleteMolecular} associated with the endpoints $s$ and $t$ are:
\begin{align*}
p_0  & =n_2+\ell_2+\ell_1-\ell'_1  \;\; \;   \textrm{for}  \;\; \;    s=0  \qquad  \textrm{and} \qquad p_1 =n_1+\ell_1+\ell_2-\ell'_2 \;\; \;   \textrm{for} \;\;    s=1\\
q_0 & = n_3+\ell_3+\ell_4-\ell'_4  \;\; \;   \textrm{for}  \;\; \;    t=0  \qquad  \textrm{and} \qquad q_1 =n_4+\ell_4+\ell_3-\ell'_3  \;\; \;    \textrm{for} \;\;    t=1.
\end{align*}

The analysis at each corner $(i,j)\in\{0,1\}^2$ is carried out using the corresponding powers $p_i$ and $q_j$.

Let $p,q>-1$ and $0<\delta,\delta_s,\delta_t<1$ be fixed. We define the localized endpoint contribution at $s=0$ by:
\begin{equation}
\mathcal E(x)=\int_0^\delta s^p\frac{\widehat k_{\nu_{12}}[R_{21}\gamma_{12}(s,x)]}{\gamma_{12}(s,x)^{n_{\gamma,12}}}\,ds.
\label{EQ:LocalizedEndpointContribution}
\end{equation}

The corresponding corner contribution at $(0,0)$, with weight $s^pt^q$, is:
\begin{equation}
K_c(x)=x^{n_x}\int_0^{\delta_s}\int_0^{\delta_t}s^pt^qF(s,t;x)j_\lambda(v(s,t)x)\,dt\,ds.
\label{EQ:LocalizedCornerContribution}
\end{equation}

We denote the limiting frequency at a corner $(s_c,t_c)$ by:
\begin{equation}
v_c=\lim_{(s,t)\to(s_c,t_c)}v(s,t)
\quad \text{with} \quad (s_c,t_c)\in\{0,1\}^2.
\label{EQ:CornerFrequency}
\end{equation}
For the corner $(0,0)$, we introduce the limiting nonoscillatory factor:
\begin{equation}
F_c(\xi,\eta)=
\frac{\widehat k_{\nu_{12}}[R_{21}\sqrt{\zeta_1^2+\xi}]}{(\zeta_1^2+\xi)^{n_{\gamma,12}/2}}
\frac{\widehat k_{\nu_{34}}[R_{34}\sqrt{\zeta_4^2+\eta}]}{(\zeta_4^2+\eta)^{n_{\gamma,34}/2}}.
\label{EQ:CornerLimitingAmplitude}
\end{equation}

\Needspace{8\baselineskip}
\begin{theorem}[Asymptotic behaviour of Feynman boundary contributions]\label{THM:FeynmanBoundary}

Let $\zeta_i>0$ for $i=1,\ldots,4$, $R_{21},R_{34}>0$, $p,q>-1$ and $n_x,\lambda\in\mathbb Z_{\geq0}$. For the parameters $\nu_{12},\nu_{34},n_{\gamma,12}$ and $n_{\gamma,34}$ in \eqref{EQ:FourCentreIndices}, the localized radial contributions defined in \eqref{EQ:LocalizedEndpointContribution} and \eqref{EQ:LocalizedCornerContribution} satisfy the following asymptotic results as $x\to\infty$.

\textup{(i)} At the endpoint $s=0$, we have:
\begin{equation}
\mathcal E(x)\sim C_e x^{-2p-2},
\label{EQ:EdgeFullKernel}
\end{equation}
where:
\begin{equation}
C_e=\int_0^\infty \xi^p\frac{\widehat k_{\nu_{12}}[R_{21}\sqrt{\zeta_1^2+\xi}]}{(\zeta_1^2+\xi)^{n_{\gamma,12}/2}}\,d\xi.
\label{EQ:EndpointCoefficient}
\end{equation}

\textup{(ii)} If $v_c>0$ and the neighbourhood of $(0,0)$ is chosen sufficiently small that $v(s,t)\geq v_c/2$, then:
\begin{equation}
K_c(x)=C_+x^{n_x-2p-2q-4}j_\lambda(v_cx)+o\!\left(x^{n_x-2p-2q-5}\right)
\quad \text{as} \quad x\to\infty,
\label{EQ:PositiveCornerLeadingTerm}
\end{equation}
where:
\begin{equation}
C_+=\int_0^\infty\int_0^\infty\xi^p\eta^q F_c(\xi,\eta)\,d\eta\,d\xi.
\label{EQ:PositiveCornerCoefficient}
\end{equation}
Consequently:
\begin{equation}
K_c(x)=O\!\left(x^{n_x-2p-2q-5}\right)
\quad \text{for} \quad v_c>0.
\label{EQ:CornerOrder}
\end{equation}
The leading term in \eqref{EQ:PositiveCornerLeadingTerm} is an asymptotic equivalent along sequences for which $|\sin(v_cx-\lambda\pi/2)|$ remains bounded away from zero.

\textup{(iii)} If $v_c=0$, then:
\begin{equation}
K_c(x)\sim C_0x^{n_x-2p-2q-4-\lambda}
\quad \text{as} \quad x\to\infty,
\label{EQ:ZeroCornerLeadingTerm}
\end{equation}
where:
\begin{equation}
C_0=\frac{1}{(2\lambda+1)!!}\int_0^\infty\int_0^\infty\xi^p\eta^q|-\xi\vv{R}_{21}+\eta\vv{R}_{34}|^\lambda F_c(\xi,\eta)\,d\eta\,d\xi.
\label{EQ:ZeroCornerCoefficient}
\end{equation}
The coefficient $C_0$ is positive, and consequently:
\begin{equation}
K_c(x)=O\!\left(x^{n_x-2p-2q-4-\lambda}\right)
\quad \text{for} \quad v_c=0.
\label{EQ:ZeroFrequencyCornerOrder}
\end{equation}
The corresponding results hold at the remaining endpoints and corners with the appropriate endpoint variables, orbital exponents and corner vectors.

\textup{(iv)} We denote by $\Omega$ the closed region obtained by excluding fixed open neighbourhoods of the four corners, relative to $[0,1]^2$. For nonempty $\Omega$, we have $a_0=\min_\Omega a(s,t)>0$. For any integrable weight $W(s,t)$ on $\Omega$, we obtain:
\begin{equation}
K_\Omega(x)=x^{n_x}\iint_\Omega W(s,t)F(s,t;x)j_\lambda(v(s,t)x)\,ds\,dt=O\!\left(x^{n_x}e^{-a_0x/2}\right).
\label{EQ:AwayFromCornerDecay}
\end{equation}
\end{theorem}

\begin{proof}
\textbf{(i) Endpoint contribution.} Near $s=0$, the leading terms in the expression for $\gamma_{12}^2(s,x)$ are $\zeta_1^2$ and $sx^2$. To examine their contributions as $x\to\infty$, we introduce the change of variable:
\begin{equation}
s=\frac{\xi}{x^2}
\quad
\text{with} \quad \xi=O(1).
\label{EQ:SEdgeScaling}
\end{equation}

Substitution into the expression for $\gamma_{12}^2(s,x)$ gives:
\begin{equation}
\gamma_{12}^2\!\left(\frac{\xi}{x^2},x\right)
=\zeta_1^2+\xi+O(x^{-2}).
\label{EQ:SEdgeGamma}
\end{equation}

This identifies an endpoint layer of width $O(x^{-2})$. For a weight $s^p$, with $p>-1$, and a fixed $\delta$ satisfying $0<\delta<1$, the change of variable \eqref{EQ:SEdgeScaling} gives:
\begin{equation}
s^p\,ds=x^{-2p-2}\xi^p\,d\xi
\quad \text{for} \quad 0\leq\xi\leq\delta x^2.
\label{EQ:EdgeWeightScaling}
\end{equation}

For $0\leq\xi\leq\delta x^2$, we have:
\begin{align}
\gamma_{12}^2\!\left(\frac{\xi}{x^2},x\right)
&=\left(1-\frac{\xi}{x^2}\right)\zeta_1^2
+\frac{\xi}{x^2}\zeta_2^2
+\xi\left(1-\frac{\xi}{x^2}\right),
\nonumber\\
&\geq
\min(\zeta_1^2,\zeta_2^2)+(1-\delta)\xi.
\label{EQ:EdgeUniformLowerBound}
\end{align}

Using the exponential decay of the Macdonald function and \eqref{EQ:EdgeUniformLowerBound}, we obtain constants $C,c>0$ and $r\geq0$, independent of $x$, such that:
\begin{equation}
\xi^p
\frac{\widehat k_{\nu_{12}}
\!\left[R_{21}\gamma_{12}\!\left(\xi/x^2,x\right)\right]}
{\gamma_{12}\!\left(\xi/x^2,x\right)^{n_{\gamma,12}}}
\leq
C\,\xi^p(1+\xi^r)e^{-c\sqrt{\xi}}
\quad \text{for} \quad 0\leq\xi\leq\delta x^2.
\label{EQ:EdgeMajorant}
\end{equation}

Since $p>-1$ and $r\geq0$, the right-hand side of \eqref{EQ:EdgeMajorant} is integrable over $[0,\infty)$. Extending the integrand on the left-hand side by zero for $\xi>\delta x^2$ and applying the dominated convergence theorem gives $x^{2p+2}\mathcal E(x)\to C_e$. Since $C_e>0$, this establishes \eqref{EQ:EdgeFullKernel}.

The same analysis applies near the endpoints $s=1$, $t=0$ and $t=1$, with the corresponding orbital exponents $\zeta_2$, $\zeta_4$ and $\zeta_3$, respectively.

For the corner contributions, we introduce the changes of variables:
\begin{equation}
s=\frac{\xi}{x^2}
\quad \text{and} \quad
t=\frac{\eta}{x^2}  \quad \Longrightarrow \quad s^p\,ds=x^{-2p-2}\xi^p\,d\xi
\quad \text{and} \quad
t^q\,dt=x^{-2q-2}\eta^q\,d\eta.
\label{EQ:CornerWeightScaling}
\end{equation}

Using \eqref{EQ:SEdgeGamma} and the corresponding relation for $t$, we obtain, for fixed $\xi$ and $\eta$:
\begin{equation}
\lim_{x\to\infty}F(\xi/x^2,\eta/x^2;x)=F_c(\xi,\eta).
\end{equation}
Applying \eqref{EQ:EdgeMajorant} to the first Macdonald factor and the corresponding inequality to the second, we obtain an integrable upper bound for $\xi^p\eta^q F(\xi/x^2,\eta/x^2;x)$ on the rectangle $[0,\delta_s x^2]\times[0,\delta_t x^2]$, independent of $x$. Extending this expression by zero outside the rectangle, the same upper bound holds over $[0,\infty)^2$.

\textbf{(ii) Nonvanishing corner frequency.} If $v_c>0$, continuity of $v(s,t)$ ensures that the frequency remains bounded away from zero in a sufficiently small neighbourhood of the corner. We may choose this neighbourhood such that:
 \begin{equation}
v(s,t)\geq v_c/2 \quad \Longrightarrow \quad v(s,t)x\geq\frac{v_c}{2}x\longrightarrow\infty
\quad \text{as} \quad x\to\infty.
\label{EQ:CornerPositiveVLargeArgument}
\end{equation}

The large-argument expansion \eqref{EQ:JLargeX} is therefore uniform in this neighbourhood, and the spherical Bessel function is of order $O(x^{-1})$.

For fixed $\xi$ and $\eta$, the linear dependence of $\vv{v}$ on the Feynman parameters gives:
\begin{equation}
v(\xi/x^2,\eta/x^2)x=v_cx+O(x^{-1}).
\end{equation}

Using \eqref{EQ:JLargeX}, we obtain:
\begin{equation}
\lim_{x\to\infty} x\left[j_\lambda(v(\xi/x^2,\eta/x^2)x)-j_\lambda(v_cx)\right]=0.
\label{EQ:CornerBesselLimit}
\end{equation}

The expression inside the limit in \eqref{EQ:CornerBesselLimit} is uniformly bounded on the scaled corner neighbourhood chosen above. We define:
\begin{equation}
H_x(\xi,\eta)=
\begin{cases}
\xi^p\eta^q F(\xi/x^2,\eta/x^2;x)  & \textrm{if} \quad (\xi,\eta) \in [0,\delta_s x^2]\times[0,\delta_t x^2]\\
0 &  \text{otherwise}.
\end{cases}
\label{EQ:CornerScaledAmplitude}
\end{equation}

Applying the dominated convergence theorem, we obtain:
\begin{equation}
\lim_{x\to\infty}\int_0^\infty\int_0^\infty H_x(\xi,\eta)\,d\eta\,d\xi=C_+.
\label{EQ:CornerAmplitudeLimit}
\end{equation}

A second application of the dominated convergence theorem, using \eqref{EQ:CornerBesselLimit}, gives:
\begin{equation}
\lim_{x\to\infty}\int_0^\infty\int_0^\infty H_x(\xi,\eta)x\left[j_\lambda\!\left(v\!\left(\frac{\xi}{x^2},\frac{\eta}{x^2}\right)x\right)-j_\lambda(v_cx)\right]\,d\eta\,d\xi=0.
\label{EQ:CornerBesselDifferenceLimit}
\end{equation}

Since $xj_\lambda(v_cx)$ is bounded, combining the two limits yields:
\begin{equation}
x^{2p+2q+5-n_x}K_c(x)-C_+xj_\lambda(v_cx)\longrightarrow0.
\label{EQ:PositiveCornerScaledLimit}
\end{equation}
This proves \eqref{EQ:PositiveCornerLeadingTerm} and \eqref{EQ:CornerOrder}. Equation \eqref{EQ:JLargeX} justifies division by the leading term along the sequences specified in the theorem.

\textbf{(iii) Vanishing corner frequency.} When $v_c=0$, the large-argument expansion of the spherical Bessel function cannot be used throughout the corner region. For the corner $(0,0)$, we have:
\begin{equation}
\vv{v}\!\left(\frac{\xi}{x^2},\frac{\eta}{x^2}\right)
=\frac{-\xi\vv{R}_{21}+\eta\vv{R}_{34}}{x^2}.
\label{EQ:ZeroFrequencyCornerVector}
\end{equation}

Consequently:
\begin{equation}
v(s,t)x\leq\frac{C(\xi+\eta)}{x},
\end{equation}
where $C$ is a positive constant depending only on the molecular geometry.

For every nonnegative integer $\lambda$, the spherical Bessel function satisfies:
\begin{equation}
|j_\lambda(z)|\leq C_\lambda z^\lambda
\quad \text{for} \quad z\geq0,
\label{EQ:SmallVGlobalBound}
\end{equation}
where $C_\lambda$ is a constant independent of $z$.

Combining this inequality with the preceding bound on $v(s,t)x$, we obtain:
\begin{equation}
|j_\lambda(v(s,t)x)|
\leq C'_\lambda x^{-\lambda}(\xi+\eta)^\lambda.
\label{EQ:ZeroFrequencyCornerBesselBound}
\end{equation}

The additional polynomial factor $(\xi+\eta)^\lambda$ is integrable against the two majorants associated with the modified Bessel factors.

Using \eqref{EQ:ZeroFrequencyCornerVector} and the small-argument expansion of the spherical Bessel function, we have, for fixed $\xi$ and $\eta$:
\begin{equation}
\lim_{x\to\infty}x^\lambda j_\lambda\!\left(v(\xi/x^2,\eta/x^2)x\right)=\frac{|-\xi\vv{R}_{21}+\eta\vv{R}_{34}|^\lambda}{(2\lambda+1)!!}.
\label{EQ:ZeroCornerBesselLimit}
\end{equation}

Applying the dominated convergence theorem using \eqref{EQ:ZeroFrequencyCornerBesselBound}, we obtain $x^{2p+2q+4+\lambda-n_x}K_c(x)\to C_0$. The coefficient is positive because $F_c>0$ and, for $\lambda>0$, the vector $-\xi\vv{R}_{21}+\eta\vv{R}_{34}$ is nonzero almost everywhere. For $\lambda=0$, the corresponding power is understood to be one. This proves \eqref{EQ:ZeroCornerLeadingTerm} and \eqref{EQ:ZeroFrequencyCornerOrder}.

\textbf{(iv) Contribution away from the corners.} The definitions in \eqref{EQ:FourCentreIndices} imply that each $\gamma$ is uniformly bounded below by the minimum of the two positive orbital exponents and by the corresponding term $x\sqrt{s(1-s)}$ or $x\sqrt{t(1-t)}$. 
For positive arguments bounded away from zero, the algebraic factors of the reduced Macdonald functions can be absorbed into an upper bound with a reduced exponential decay rate.
Thus, for fixed radial parameters, there exists $C>0$ independent of $s,t,x$ such that:
\begin{equation}
|F(s,t;x)|\leq C\exp[-a(s,t)x/2].
\label{EQ:UniformExponentialBound}
\end{equation}

The continuous function $a(s,t)$ vanishes only at the four corners. Since $\Omega$ is compact, the minimum $a_0$ of $a(s,t)$ on $\Omega$ is strictly positive. The spherical Bessel function is bounded on the nonnegative real axis, by continuity and its large-argument expansion. Therefore:
\begin{equation}
|K_\Omega(x)|\leq C' x^{n_x}e^{-a_0x/2}\iint_\Omega|W(s,t)|\,ds\,dt.
\label{EQ:AwayFromCornerMajorant}
\end{equation}
This proves \eqref{EQ:AwayFromCornerDecay}.

At the other corners, the proof follows by using the distances from the corresponding endpoints. More explicitly, for $i,j\in\{0,1\}$, we use:
\begin{equation}
s=i+(1-2i)\xi/x^2\quad\text{and}\quad t=j+(1-2j)\eta/x^2.
\label{EQ:GeneralCornerScaling}
\end{equation}

The weight exponents are $p_i,q_j$. The limiting exponents in the two Macdonald factors are, respectively, $\zeta_1$ for $i=0$ and $\zeta_2$ for $i=1$, and $\zeta_4$ for $j=0$ and $\zeta_3$ for $j=1$. The limiting frequency vectors are:
\begin{equation}
\begin{aligned}
\vv{v}_{00}&=\vv{R}_{14}+\vv{R}_{21}-\vv{R}_{34} & \textrm{and} \quad \vv{v}_{01} & =\vv{R}_{14}+\vv{R}_{21}\\
\vv{v}_{10}&=\vv{R}_{14}-\vv{R}_{34}                     & \textrm{and} \quad \vv{v}_{11} & =\vv{R}_{14}.
\end{aligned}
\label{EQ:AllCornerFrequencies}
\end{equation}
When $\vv{v}_{ij}=\vv{0}$, the vector in the coefficient \eqref{EQ:ZeroCornerCoefficient} is replaced by:
\begin{equation}
-(1-2i)\xi\vv{R}_{21}+(1-2j)\eta\vv{R}_{34}.
\label{EQ:GeneralZeroCornerVector}
\end{equation}
The same majorants and limits then apply.
\end{proof}

Theorem~\ref{THM:FeynmanBoundary}(iv) shows that algebraically decreasing contributions can arise only near the corners. The complementary Feynman weights, such as $(1-s)^{p_1}(1-t)^{q_1}$ near $(0,0)$, are bounded on the chosen corner neighbourhood and tend to one under the scaling \eqref{EQ:CornerWeightScaling}. They do not change the leading coefficients of the localized radial contributions. 
A vanishing corner frequency corresponds to a molecular integral involving at most three distinct centres, whereas the frequency can vanish in the interior of the Feynman parameter domain even when all four centres are distinct.

The leading expressions in Theorem~\ref{THM:FeynmanBoundary} concern the localized radial contribution \eqref{EQ:LocalizedCornerContribution}. The angular-weighted contributions in the complete molecular expression require a separate limiting argument when the corner frequency vanishes.

We now examine the behaviour of $a(s,t)$ and $\rho(s,t)$ at the Gauss--Legendre quadrature nodes closest to the corners of the Feynman parameter domain.

\Needspace{7\baselineskip}
\begin{corollary}[Behaviour at quadrature nodes near the corners] \label{COR:CornerRho}
Under the assumptions of Theorem~\ref{THM:FeynmanBoundary}, let $N_{st}$ denote the Gauss--Legendre quadrature order in each Feynman variable. We set $d=1$ for ordinary Gauss--Legendre quadrature and $d=2$ for Gauss--Legendre quadrature combined with the changes of variables $s=\sin^2(\pi u/2)$ and $t=\sin^2(\pi w/2)$.

At the quadrature nodes closest to a corner, as $N_{st}\to\infty$, we have:
\begin{equation}
a(s,t)=\Theta(N_{st}^{-d}),
\label{EQ:CornerDecayRateScaling}
\end{equation}
and:
\begin{equation}
\rho(s,t)=
\begin{cases}
\Theta(N_{st}^{d}), & v_c>0,\\[2pt]
O(N_{st}^{-d}), & v_c=0,
\end{cases}
\label{EQ:CornerRhoScaling}
\end{equation}
where $\Theta$ denotes two-sided bounds by positive constant multiples.
\end{corollary}

\begin{proof}
For ordinary Gauss--Legendre quadrature, the extreme zeros of the Legendre polynomial imply that the distances of the nodes closest to the endpoints are of order $N_{st}^{-2}$ \cite{DLMF-26}.

For the sine-squared transformation, $s\sim\pi^2u^2/4$ as $u\to0$ and $1-s\sim\pi^2(1-u)^2/4$ as $u\to1$, with analogous relations for $t$. The corresponding distances in the Feynman variables are therefore of order $N_{st}^{-4}$. In either case, the endpoint distances are of order $N_{st}^{-2d}$ and \eqref{EQ:Rho4} gives \eqref{EQ:CornerDecayRateScaling}.

If $v_c>0$, the frequency tends to a nonzero limit. If $v_c=0$, the affine dependence of $\vv{v}(s,t)$ on $s$ and $t$ gives $v(s,t)=O(N_{st}^{-2d})$. Using $\rho(s,t)=v(s,t)/a(s,t)$ and the estimate \eqref{EQ:CornerDecayRateScaling}, we obtain \eqref{EQ:CornerRhoScaling}.
\end{proof}

The asymptotic behaviour of $\rho(s,t)$ provides a basis for the choice of the numerical method. When $v_c>0$, the radial integrand becomes weakly damped while remaining oscillatory, favouring the use of Fourier-type DE quadrature. When $v_c=0$, the ratio $\rho(s,t)$ tends to zero at the quadrature nodes closest to the corner as $N_{st}$ increases, favouring the use of the moment expansion developed in the next section.

If the frequency vanishes at the corner $(0,0)$, the triangle inequality yields $v(s,t)\leq R_{21}s+R_{34}t$. It follows from \eqref{EQ:Rho4} that, for $s,t\in(0,1)$:
\begin{equation}
\rho(s,t)\leq \frac{R_{21}s+R_{34}t}{R_{21}\sqrt{s(1-s)}+R_{34}\sqrt{t(1-t)}}\leq \max\!\left\{\sqrt{\frac{s}{1-s}},\sqrt{\frac{t}{1-t}}\right\}.
\label{EQ:CornerRhoBound}
\end{equation}

The second inequality follows by writing the fraction as a weighted average. For a prescribed threshold $0<\rho_*\leq1$, we have $\rho(s,t)\leq\rho_*$ in the square defined by:
\begin{equation*}
0<s,t\leq\frac{\rho_*^2}{1+\rho_*^2}.
\end{equation*}
Analogous results hold at the other corners with vanishing frequency. 
The condition $\rho(s,t)\leq\rho_*$ may also be satisfied outside these squares.

\Needspace{8\baselineskip}
\begin{corollary}[Angular-weighted corner contributions]\label{COR:AngularCorner}
Under the assumptions of Theorem~\ref{THM:FeynmanBoundary}, let $\widetilde K_c(x)$ denote the integral \eqref{EQ:LocalizedCornerContribution} with the additional factor $Y_\lambda^{m_\lambda}(\widehat{\vv v})$ in the integrand. Define the regular solid harmonic $\mathcal Y_\lambda^m(\vv w)=|\vv w|^\lambda Y_\lambda^m(\widehat{\vv w})$, extended continuously to the origin. If $v_c>0$, then:
\begin{equation}
\widetilde K_c(x)=C_+Y_\lambda^{m_\lambda}(\widehat{\vv v}_c)x^{n_x-2p-2q-4}j_\lambda(v_cx)+o(x^{n_x-2p-2q-5}).
\label{EQ:AngularPositiveCorner}
\end{equation}
If $v_c=0$, then:
\begin{equation}
\widetilde K_c(x)=x^{n_x-2p-2q-4-\lambda}\left[\widetilde C_0+o(1)\right],
\label{EQ:AngularZeroCorner}
\end{equation}
where at $(0,0)$:
\begin{equation}
\widetilde C_0=\frac{1}{(2\lambda+1)!!}\int_0^\infty\int_0^\infty
\xi^p\eta^q F_c(\xi,\eta)\mathcal Y_\lambda^{m_\lambda}(-\xi\vv R_{21}+\eta\vv R_{34})\,d\eta\,d\xi.
\label{EQ:AngularZeroCornerCoefficient}
\end{equation}
The coefficient $\widetilde C_0$ may vanish due to the angular factor. The asymptotic equivalence in the vanishing-frequency case holds if $\widetilde C_0\ne0$; otherwise the contribution is of smaller order.
\end{corollary}

\begin{proof}
For $v_c>0$, the spherical harmonic is continuous at the limiting direction and bounded on the unit sphere. The dominated convergence argument in Theorem~\ref{THM:FeynmanBoundary}(ii), with this factor included, gives \eqref{EQ:AngularPositiveCorner}. At $v_c=0$, put $\vv w=-\xi\vv R_{21}+\eta\vv R_{34}$ in \eqref{EQ:ZeroFrequencyCornerVector}. For fixed $\xi,\eta$, the small-argument expansion yields:
\begin{equation}
x^\lambda j_\lambda(|\vv w|/x)Y_\lambda^{m_\lambda}(\widehat{\vv w})\longrightarrow \frac{\mathcal Y_\lambda^{m_\lambda}(\vv w)}{(2\lambda+1)!!}.
\end{equation}
At $\vv w=\vv0$ the product is interpreted by continuity. The bound in \eqref{EQ:ZeroFrequencyCornerBesselBound} multiplied by the supremum of the spherical harmonic supplies the same integrable majorant as in part (iii) of the theorem. Dominated convergence gives \eqref{EQ:AngularZeroCorner}--\eqref{EQ:AngularZeroCornerCoefficient}. The other corners follow by replacing $\vv w$ by \eqref{EQ:GeneralZeroCornerVector}.
\end{proof}

For example, $\mathcal Y_1^0(\vv w)=\sqrt{3/(4\pi)}\,w_z$. If both translation vectors $\vv R_{21}$ and $\vv R_{34}$ lie in the $xy$-plane at a vanishing corner, then $w_z=0$ and $\widetilde C_0=0$, although the radial coefficient $C_0$ is positive. More generally, the regular solid harmonic is a homogeneous polynomial, so \eqref{EQ:AngularZeroCornerCoefficient} is a finite linear combination of products of one-dimensional moments. 
Additional cancellations may occur when summing the terms associated with different angular-momentum indices or the contributions from different corners.
The radial estimates of Theorem~\ref{THM:FeynmanBoundary} remain upper bounds for the corresponding angular-weighted contributions.

To illustrate numerically the endpoint and corner asymptotics established in Theorem~\ref{THM:FeynmanBoundary} and Corollary~\ref{COR:AngularCorner}, we introduce the ratios:
\begin{align}
\mathcal R_e(x) &= \frac{x^{2p+2}\mathcal E(x)}{C_e}
&&\text{for \quad endpoint contribution}, \nonumber\\
\mathcal R_0(x) &= \frac{x^{2p+2q+4+\lambda-n_x}K_c(x)}{C_0}
&&\text{for \quad corner contribution }(v_c=0), \nonumber\\
\widetilde{\mathcal R}_0(x) &= \frac{x^{2p+2q+4+\lambda-n_x}\widetilde K_c(x)}{\widetilde C_0}
&&\text{for \quad  angular-weighted corner contribution }(v_c=0),
\label{EQ:BoundaryRatios}
\end{align}
where $\widetilde C_0\neq0$ in the last ratio.

For corner contribution, $v_c>0$, we consider the scaled absolute discrepancy:
\begin{equation}
\mathcal D_+(x)=v_c x\left|\frac{x^{2p+2q+4-n_x}K_c(x)}{C_+}-j_\lambda(v_c x)\right|.
\label{EQ:PositiveCornerResidual}
\end{equation}

The latter avoids division by the oscillatory leading term, which vanishes at the zeros of the spherical Bessel function $j_\lambda(v_cx)$.

\begin{figure}[!htb]
\centering
\includegraphics[width=0.65\linewidth]{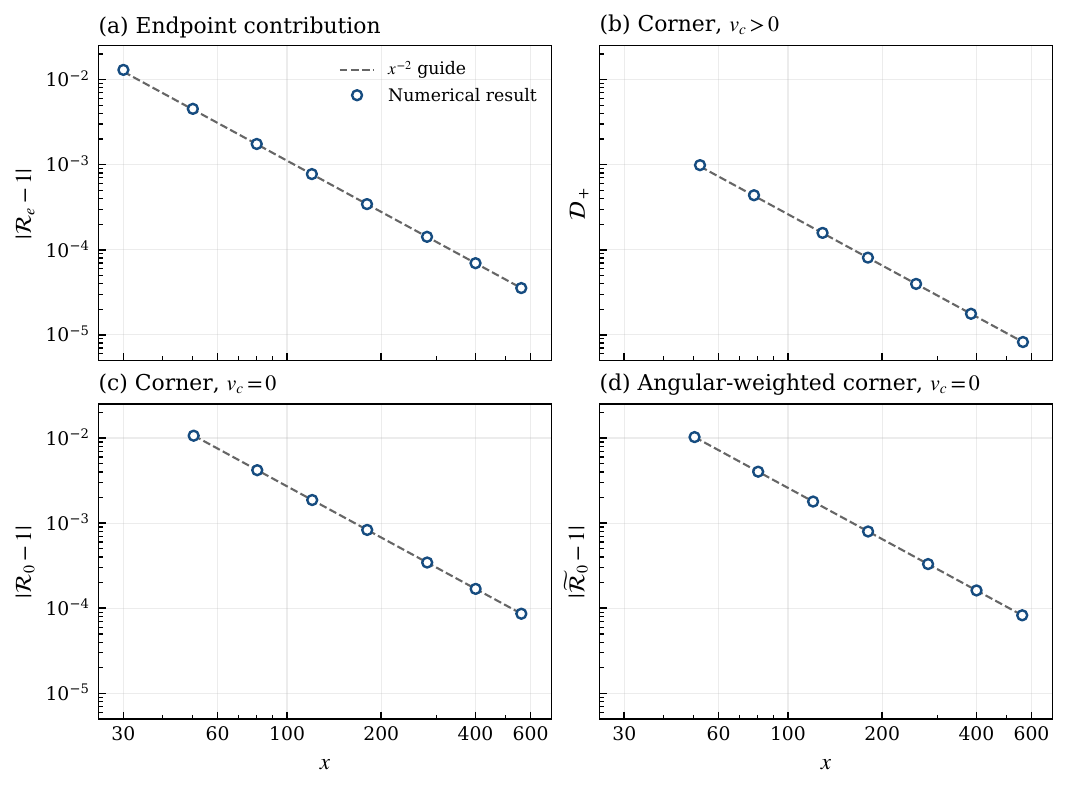}
\caption{\footnotesize Numerical illustration of the endpoint and corner asymptotics established in Theorem~\ref{THM:FeynmanBoundary} and Corollary~\ref{COR:AngularCorner}. The dashed lines are proportional to $x^{-2}$.}
\label{FIG:BoundaryConfirmation}
\end{figure}

The asymptotic results established above imply that $\mathcal R_e(x)$, $\mathcal R_0(x)$ and $\widetilde{\mathcal R}_0(x)$ tend to one, whereas $\mathcal D_+(x)$ tends to zero as $x\to\infty$. These convergence properties are illustrated in Figure~\ref{FIG:BoundaryConfirmation}.

All four discrepancies exhibit a decrease consistent with $x^{-2}$ over the interval considered.

In Figure~\ref{FIG:BoundaryConfirmation}(b), the expansion $v(\xi/x^2,\eta/x^2)x=v_c x-\xi/x+O(x^{-3})$ for fixed $\xi$ and $\eta$ shows that the first-order phase correction is proportional to $x^{-1}\cos(v_c x)$ and therefore vanishes at the selected sampling points.

Sampling instead at $v_c x=(k+1/4)\pi$ yields $\mathcal D_+=5.41\times10^{-2}$ for $k=20$ and $5.02\times10^{-3}$ for $k=220$, consistent with an $x^{-1}$ decrease. Both observations are consistent with Theorem~\ref{THM:FeynmanBoundary}, which establishes that $\mathcal D_+(x)\to0$.

\section{Moment expansion for small frequencies}\label{SEC:MomentExpansion}

We now examine the behaviour of the radial integral as the frequency $v$ tends to zero, treating $v$ as a variable and keeping the Feynman parameters $s$ and $t$ fixed.

For $s$ and $t$ in a compact subset of $(0,1)^2$, the product of the two modified Bessel factors decreases exponentially and admits a uniform exponential majorant. By inequality \eqref{EQ:SmallVGlobalBound}, $v^{-\lambda}j_\lambda(vx)$ is bounded by $C_\lambda x^\lambda$ for $v>0$. From expansion \eqref{EQ:SphericalBesselSmallZ}, we have:
\begin{equation}
\frac{j_\lambda(vx)}{v^\lambda}
\longrightarrow \frac{x^\lambda}{(2\lambda+1)!!}
\quad \text{when} \quad v\to0.
\label{EQ:SmallVPointwise}
\end{equation}

Using the exponential majorant, we obtain by dominated convergence:
\begin{equation}
\lim_{v\to0^+}\frac{\mathcal J_\lambda(s,t)}{v^\lambda}=\frac{1}{(2\lambda+1)!!}\int_0^\infty x^{n_x+\lambda}F(s,t;x)\,dx.
\label{EQ:SmallVLimit}
\end{equation}

In the complete molecular expression \eqref{EQ:CompleteMolecular}, the product $v^\lambda Y_\lambda^m(\widehat{\vv{v}})$ is interpreted as a regular solid harmonic. Thus, the undefined direction $\widehat{\vv{v}}$ at $\vv{v}=\vv{0}$ does not introduce a singularity. The above estimates hold on compact subsets of $(0,1)^2$ but are not necessarily uniform over the closed Feynman parameter domain.

Using the power series of the spherical Bessel function, we extend the small-frequency analysis to derive a convergent moment expansion:
\begin{equation}
j_\lambda(z)=\sum_{q=0}^{\infty}
\frac{(-1)^q z^{\lambda+2q}}{2^q q!(2\lambda+2q+1)!!}.
\label{EQ:FourCentreBesselSeries}
\end{equation}

For fixed $s,t\in(0,1)$, we define the moments:
\begin{equation}
\mathcal M_q(s,t)=\int_0^\infty x^{n_x+\lambda+2q} F(s,t;x)\,dx
\quad \text{for} \quad q=0,1,\ldots.
\label{EQ:FourCentreMoments}
\end{equation}

\Needspace{8\baselineskip}
\begin{proposition}[Absolute convergence of the moment expansion]\label{PROP:MomentExpansion}

Let $s,t\in(0,1)$ be fixed, with positive orbital exponents and $R_{21},R_{34}>0$. For nonnegative integers $n_x$ and $\lambda$, we suppose that:
\begin{equation}
A_\lambda(s,t;x)\sim C(s,t)x^\kappa e^{-a(s,t)x}
\quad \text{as} \quad x\to\infty
\quad \text{with} \quad C(s,t)>0.
\end{equation}
We consider the moment series:
\begin{equation}
\sum_{q=0}^{\infty}T_q
\quad \text{with} \quad
T_q=\frac{(-1)^qv^{\lambda+2q}\mathcal M_q(s,t)}{2^q q!(2\lambda+2q+1)!!}.
\label{EQ:MomentTerms}
\end{equation}
The radius of convergence of this series in the complex $v$-plane is $a(s,t)$. Setting $\rho=|v|/a(s,t)$, we have absolute convergence for $\rho<1$ and divergence for $\rho>1$. For $\rho=1$, absolute convergence holds if and only if $\kappa<0$.

For the molecular indices given in \eqref{EQ:FourCentreIndices}, we have $\kappa<0$, so that $\rho\leq1$ is the necessary and sufficient condition for absolute convergence.

Under the conditions of absolute convergence, we obtain:
\begin{equation}
\mathcal J_\lambda(s,t)=\sum_{q=0}^{\infty}T_q.
\label{EQ:FourCentreMomentSeries}
\end{equation}
Furthermore, for fixed $s$ and $t$, we have:
\begin{equation}
\mathcal J_\lambda(s,t)=\frac{\mathcal M_0(s,t)}{(2\lambda+1)!!}v^\lambda+O(v^{\lambda+2})
\quad\text{as}\quad v\to0.
\label{EQ:MomentSmallFrequencyRemainder}
\end{equation}
\end{proposition}

\begin{proof}
For fixed $s$ and $t$, we set $C=C(s,t)$ and $a=a(s,t)$. From the asymptotic behaviour of $A_\lambda=x^{n_x}F$, we obtain:
\begin{equation}
\mathcal M_q(s,t)\sim \frac{C\,\Gamma(2q+\lambda+\kappa+1)}{a^{2q+\lambda+\kappa+1}}\quad\text{as}\quad q\to\infty.
\label{EQ:MomentLargeOrder}
\end{equation}
To establish \eqref{EQ:MomentLargeOrder}, we choose, for any $0<\varepsilon<1$, a sufficiently large fixed $X$ such that:
\begin{equation}
1-\varepsilon\leq\frac{A_\lambda(s,t;x)}{Cx^\kappa e^{-ax}}\leq1+\varepsilon
\quad\text{for}\quad x\geq X.
\end{equation}
The contributions of the integrals over $[0,X]$ become negligible relative to the gamma integral as $q\to\infty$, since they grow at most exponentially in $q$, whereas the gamma factor grows faster than any exponential in $q$. Letting $\varepsilon\to0$, we obtain \eqref{EQ:MomentLargeOrder}.

Using the identity:
\begin{equation}
2^q q!(2\lambda+2q+1)!!=\frac{q!(2q+2\lambda+1)!}{2^\lambda(q+\lambda)!},
\end{equation}
and the asymptotic behaviour of the ratios of gamma functions, we obtain, for fixed $v\neq0$:
\begin{equation}
|T_q|\sim \frac{C|v|^\lambda 2^{\kappa-1}}{a^{\lambda+\kappa+1}}q^{\kappa-1}\rho^{2q}
\quad\text{as}\quad q\to\infty.
\label{EQ:MomentTermAsymptotic}
\end{equation}
We deduce that:
\begin{equation*}
\lim_{q\to\infty}\left|\frac{T_{q+1}}{T_q}\right|=\rho^2.
\end{equation*}
The ratio test gives absolute convergence for $\rho<1$ and divergence for $\rho>1$. For $\rho=1$, we deduce from \eqref{EQ:MomentTermAsymptotic} that the series converges absolutely if and only if $\kappa<0$.

For the molecular indices given in \eqref{EQ:FourCentreIndices}, we obtain from \eqref{EQ:AmplitudeFixedInterior}:
\begin{equation*}
\kappa=-(n_1+n_2+n_3+n_4)-j_{12}-j_{34}-2<0.
\end{equation*}
We conclude that $\rho\leq1$ is the necessary and sufficient condition for absolute convergence of the moment expansion for these indices.

Since $F$ is positive and $\sum_{q=0}^{\infty}|T_q|<\infty$, we can integrate \eqref{EQ:FourCentreBesselSeries} term by term to obtain \eqref{EQ:FourCentreMomentSeries}.

Finally, for any fixed $0<v_*<a$ and $|v|\leq v_*$, we factor out $v^{\lambda+2}$ from the terms with $q\geq1$. By absolute convergence, the remaining series is uniformly bounded. Separating the term corresponding to $q=0$, we obtain \eqref{EQ:MomentSmallFrequencyRemainder}.
\end{proof}

The convergence condition in Proposition~\ref{PROP:MomentExpansion} is pointwise for fixed $s,t\in(0,1)$ and is not necessarily uniform over the closed Feynman parameter domain. At $v=0$, expansion \eqref{EQ:FourCentreMomentSeries} gives $\mathcal J_0=\mathcal M_0$ and $\mathcal J_\lambda=0$ for $\lambda>0$.

\Needspace{8\baselineskip}
\begin{corollary}[Truncation error of the moment expansion]\label{COR:MomentTruncation}
Under the assumptions of Proposition~\ref{PROP:MomentExpansion}, let $Q$ be a nonnegative integer and define:
\begin{equation}
\mathcal J_\lambda^{(Q)}(s,t)=\sum_{q=0}^Q\frac{(-1)^qv^{\lambda+2q}}{2^q q!(2\lambda+2q+1)!!}\mathcal M_q(s,t).
\label{EQ:TruncatedMomentSeries}
\end{equation}
For real $v$, the absolute truncation error satisfies:
\begin{equation}
\left|\mathcal J_\lambda(s,t)-\mathcal J_\lambda^{(Q)}(s,t)\right|\leq B_Q(s,t;v)=\frac{|v|^{\lambda+2Q+2}\mathcal M_{Q+1}(s,t)}{2^{Q+1}(Q+1)!(2\lambda+2Q+3)!!}.
\label{EQ:MomentTruncationBound}
\end{equation}
\end{corollary}

\begin{proof}
Using the integral representation of the spherical Bessel function \cite{DLMF-26} with the change of variable $u=\cos\theta$, we obtain:
\begin{equation}
j_\lambda(z)=\frac{z^\lambda}{2^{\lambda+1}\lambda!}\int_{-1}^1(1-u^2)^\lambda\cos(zu)\,du.
\label{EQ:SphericalBesselCosineIntegral}
\end{equation}
Applying Taylor's theorem to the cosine function through degree $2Q+1$, we obtain:
\begin{equation}
\left|\cos(zu)-\sum_{q=0}^Q\frac{(-1)^q(zu)^{2q}}{(2q)!}\right|\leq\frac{|zu|^{2Q+2}}{(2Q+2)!}\quad\text{for}\quad z,u\in\mathbb R.
\label{EQ:CosineTaylorBound}
\end{equation}
Substituting this inequality into \eqref{EQ:SphericalBesselCosineIntegral} and using the beta integral $\int_{-1}^1 u^{2q}(1-u^2)^\lambda\,du=B(q+1/2,\lambda+1)$ gives:
\begin{equation}
\left|j_\lambda(z)-\sum_{q=0}^Q\frac{(-1)^qz^{\lambda+2q}}{2^q q!(2\lambda+2q+1)!!}\right|\leq\frac{|z|^{\lambda+2Q+2}}{2^{Q+1}(Q+1)!(2\lambda+2Q+3)!!}.
\label{EQ:BesselTruncationBound}
\end{equation}
Taking $z=vx$, multiplying by the nonnegative amplitude $x^{n_x}F(s,t;x)$ and integrating over $[0,\infty)$ yields \eqref{EQ:MomentTruncationBound}.
\end{proof}

The upper bound in \eqref{EQ:MomentTruncationBound} is the magnitude of the first omitted term, providing an absolute truncation criterion requiring the evaluation of only one additional moment.

Although the moment expansion converges absolutely for $\rho\leq1$, we use a threshold of $\rho_*=0.4$ in the numerical calculations to achieve high accuracy with a relatively small number of moments. At this threshold, the limiting ratio of the magnitudes of successive terms is $\rho_*^2=0.16$. For $\rho>\rho_*$, we use S-DE or D-DE quadrature.

\subsection{Conditioning of the original and \texorpdfstring{$S$}{S}-transformed representations}

For fixed $s,t\in(0,1)$, we define the cancellation factor of the original radial integral by:
\begin{equation}
\mathcal C_\lambda^{\mathrm{orig}}(v)=\frac{\int_0^\infty x^{n_x}F(s,t;x)|j_\lambda(vx)|\,dx}{|\mathcal J_\lambda(s,t)|}.
\label{EQ:OriginalCancellationFactor}
\end{equation}

Dividing both the numerator and the denominator by $v^\lambda$ and using \eqref{EQ:SmallVPointwise} and the majorant used to establish \eqref{EQ:SmallVLimit}, we obtain the same positive limit $\mathcal M_0/(2\lambda+1)!!$. Consequently:
\begin{equation*}
\lim_{v\to0^+}\mathcal C_\lambda^{\mathrm{orig}}(v)=1.
\end{equation*}

We conclude that the original radial representation does not exhibit intrinsic cancellation as $v\to0^+$ for fixed $s$ and $t$. This does not exclude cancellation between angular contributions in the complete molecular integral.

To examine the behaviour of the $S$-transformed representation as $v\to0^+$, we expand the sine function in powers of $v$. For any nonnegative integer $N$, we obtain:
\begin{equation}
\int_0^\infty G_\lambda(s,t;x)\sin(vx)\,dx
=\sum_{k=0}^{N}\frac{(-1)^k v^{2k+1}}{(2k+1)!}
\underbrace{\int_0^\infty x^{2k+1}G_\lambda(s,t;x)\,dx}_{L_k}
+O(v^{2N+3}).
\label{EQ:TransformedMomentExpansion}
\end{equation}

The behaviour of $G_\lambda$ at the origin and its exponential decay at infinity ensure the convergence of the integrals defining $L_k$ and the integrability of the Taylor remainder.

Setting:
\begin{equation*}
f=x^{n_x+\lambda-1}F
\quad\text{and}\quad
g_j=\left(\frac{d}{x\,dx}\right)^j f \quad\text{for}\quad 0\leq j\leq\lambda,
\end{equation*}
we obtain, by successive applications of WIBP:
\begin{equation}
L_k=0\quad\text{for}\quad 0\leq k<\lambda \quad\text{and}\quad L_\lambda=(-1)^\lambda 2^\lambda\lambda!\mathcal M_0.
\label{EQ:TransformedMomentCancellation}
\end{equation}

Indeed, for $0\leq j\leq\lambda-1$ and $k\geq1$, we have:
\begin{equation*}
\int_0^\infty x^{2k+1}\left(\frac{d}{x\,dx}\right)g_j(x)\,dx=-2k\int_0^\infty x^{2k-1}g_j(x)\,dx.
\end{equation*}
For $k=0$, the integral on the left-hand side vanishes. The boundary terms vanish since $g_j=O(x^{n_x+\lambda-1-2j})$ as $x\to0^+$, with $n_x+\lambda-1-2j\geq1$ by \eqref{EQ:AngularParity}, and $g_j$ decays exponentially at infinity. For $k<\lambda$, we obtain zero after $k+1$ applications of WIBP, whereas for $k=\lambda$, we obtain the expression for $L_\lambda$ after $\lambda$ applications of WIBP.

Setting $N=\lambda$ in \eqref{EQ:TransformedMomentExpansion} and using \eqref{EQ:TransformedMomentCancellation}, we obtain:
\begin{equation}
\int_0^\infty G_\lambda(s,t;x)\sin(vx)\,dx=\frac{\mathcal M_0}{(2\lambda+1)!!}v^{2\lambda+1}+O(v^{2\lambda+3}).
\label{EQ:TransformedSmallFrequency}
\end{equation}

The exponential decay of $G_\lambda$ ensures the integrability of the Taylor remainder. On the other hand, using $|\sin(vx)|/v\leq x$ for $v>0$, we obtain:
\begin{equation}
\int_0^\infty|G_\lambda(s,t;x)\sin(vx)|\,dx\sim v\int_0^\infty x|G_\lambda(s,t;x)|\,dx
\quad\text{as}\quad v\to0^+.
\end{equation}
Since $\mathcal M_0>0$, we deduce the asymptotic behaviour of the cancellation factor of the $S$-transformed representation:
\begin{equation}
\mathcal C_\lambda^{S}(v)=\frac{\int_0^\infty|G_\lambda(s,t;x)\sin(vx)|\,dx}{\left|\int_0^\infty G_\lambda(s,t;x)\sin(vx)\,dx\right|}\sim \frac{(2\lambda+1)!!\int_0^\infty x|G_\lambda(s,t;x)|\,dx}{\mathcal M_0}\,v^{-2\lambda}.
\label{EQ:SCancellationFactor}
\end{equation}
Using $\rho=v/a$, we can write:
\begin{equation*}
\mathcal C_\lambda^{S}(v)\sim B_\lambda(s,t)\rho^{-2\lambda}
\quad\text{with}\quad
B_\lambda(s,t)=\frac{(2\lambda+1)!!}{a^{2\lambda}\mathcal M_0}\int_0^\infty x|G_\lambda(s,t;x)|\,dx.
\end{equation*}
For $\lambda>0$, the cancellation factor increases as $\rho$ decreases, with a potential loss of approximately $2\lambda\log_{10}(1/\rho)$ significant decimal digits, up to an additive constant depending on the radial parameters. For $\lambda=0$, the cancellation factor tends to one.

The above results concern the conditioning of the integral representations independently of the quadrature method. They do not provide bounds for the discretization errors and are not necessarily uniform as $s$ and $t$ approach the boundaries of the Feynman domain.

We now consider the Fourier-type DE change of variable $x=(\mathcal M/v)\phi_2(\tau;\mathcal M)$. The ratio of the scaling factor $\mathcal M/v$ to the characteristic decay length $1/a$ is $\mathcal M/\rho$. For fixed $\mathcal M$, decreasing $\rho$ shifts the relevant part of the radial integrand towards smaller values of $\phi_2$, where the quadrature resolution and truncation may become inadequate. This difficulty is independent of cancellation in the $S$-transformed integrand and may occur even for $\lambda=0$. By using the original amplitude and evaluating nonoscillatory moments, we avoid both difficulties.

\begin{figure}[H]
\centering
\includegraphics[width=0.6\linewidth]{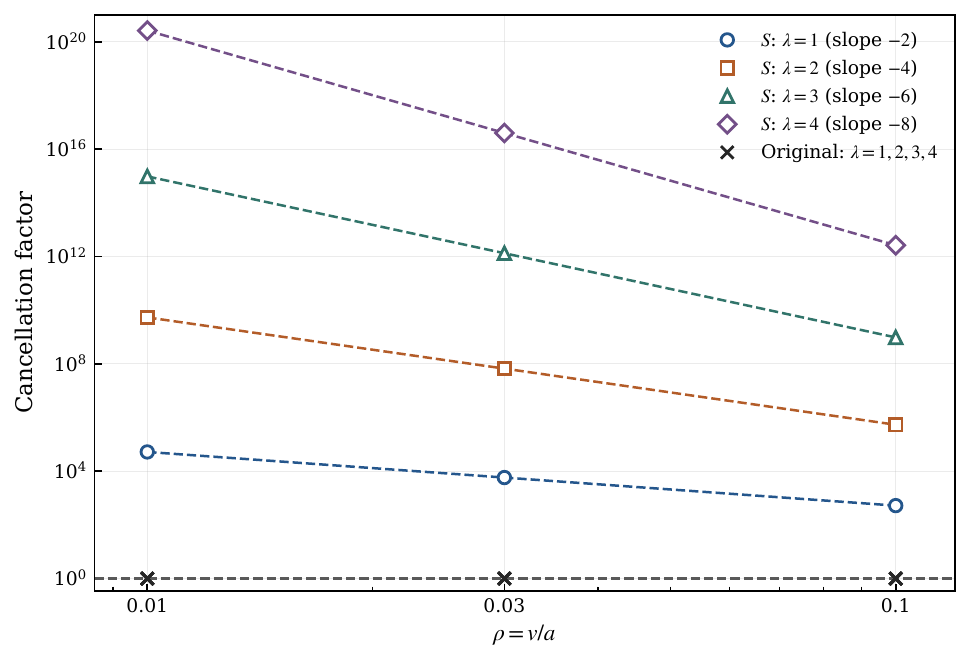}
\caption{\footnotesize Cancellation factors of the original and $S$-transformed representations for $\lambda=1,2,3,4$, with the radial parameters of Figure~\ref{FIG:DirectSDEComparison} ($a=1$). The symbols denote numerical values at $\rho=0.01,0.03,0.1$, and the dashed lines represent the asymptotic predictions: unity for the original representation and $B_\lambda(s,t)\rho^{-2\lambda}$ for the $S$-transformed representation.
}
\label{FIG:SDEConditioning}
\end{figure}

In Figure~\ref{FIG:SDEConditioning}, we illustrate numerically the asymptotic behaviour of the cancellation factors established in \eqref{EQ:OriginalCancellationFactor} and \eqref{EQ:SCancellationFactor}. We discuss the numerical results in Section~\ref{SEC:NumericalAnalysis}.

The numerical results in Figure~\ref{FIG:SDEConditioning} confirm the asymptotic behaviour established above. The absolute integrals are evaluated by adaptive quadrature, while the denominator of the $S$-transformed cancellation factor is evaluated using the original radial integral and the exact $S$ identity to avoid cancellation errors. The cancellation factors of the original representation agree with unity to working precision, whereas those of the $S$-transformed representation exhibit the predicted asymptotic behaviour $B_\lambda(s,t)\rho^{-2\lambda}$.

\section{Accelerated evaluation of the transformed amplitude and moments}\label{SEC:AcceleratedAlgorithms}

To evaluate the amplitude $G_\lambda$ in \eqref{EQ:STransformedAmplitude}, we compute its successive derivatives analytically. For either pair of orbitals, we write $\gamma^2=c+u(1-u)x^2$, where $u=s$ or $t$ and $c$ is independent of $x$.

The differentiation identity for the reduced Macdonald function follows from the derivative of $z^\nu K_\nu(z)$:
\begin{equation}
\frac{d}{dz}\widehat k_\nu(z)=-z\widehat k_{\nu-1}(z).
\label{EQ:ReducedMacdonaldDerivativeIdentity}
\end{equation}
Applying the chain and product rules, we obtain:
\begin{equation}
\left(\frac{d}{x dx}\right)
\!\left[\frac{\widehat k_\nu(R\gamma)}{\gamma^{n_\gamma}}\right]
=-u(1-u)\left[
\frac{R^2\widehat k_{\nu-1}(R\gamma)}{\gamma^{n_\gamma}}
+\frac{n_\gamma\widehat k_\nu(R\gamma)}{\gamma^{n_\gamma+2}}
\right] \quad \text{for } \quad u=s\text{ or }t.
\label{EQ:AnalyticMacdonaldDerivative}
\end{equation}

Successive applications of \eqref{EQ:AnalyticMacdonaldDerivative} yield a finite recurrence, but its repeated evaluation can be expensive for large $\lambda$.

The reduced Macdonald functions involved in \eqref{EQ:J} are of half-integer order. For positive half-integer orders, we have the finite representation \cite{DLMF-26}:
\begin{equation}
\widehat{k}_{n+1/2}(z)
=e^{-z}z^n\sum_{j=0}^{n}
\frac{(n+j)!}{j!(n-j)!(2z)^j}
\quad \text{for} \quad n=0,1,\ldots.
\label{EQ:FastHalfInteger}
\end{equation}

Successive differentiation in \eqref{EQ:AnalyticMacdonaldDerivative} may, however, lead to negative orders. In this case, using the identity $K_{-\nu}(z)=K_\nu(z)$, we obtain:
\begin{equation}
\widehat k_{-\nu}(z)=z^{-2\nu}\widehat k_\nu(z)
\quad \text{for} \quad \nu>0.
\end{equation}

Using \eqref{EQ:FastHalfInteger} and \eqref{EQ:AnalyticMacdonaldDerivative}, we express the successive derivatives of the modified Bessel factors in terms of elementary functions.

Writing:
\begin{equation}
F(s,t;x)=F_{12}(s;x)F_{34}(t;x),
\end{equation}
for the two modified Bessel factors in \eqref{EQ:SProductOperator} and applying the generalized Leibniz rule to \eqref{EQ:STransformedAmplitude}, we obtain:
\begin{equation}
G_\lambda(s,t;x)
=\sum_{\substack{i,j,k\geq0\\i+j+k=\lambda}}
\frac{\lambda!}{i!\,j!\,k!}
\left(\frac{d}{x\,dx}\right)^{i}x^{n_x+\lambda-1}
\left(\frac{d}{x\,dx}\right)^{j}F_{12}(s;x)
\left(\frac{d}{x\,dx}\right)^{k}F_{34}(t;x).
\label{EQ:FastAmplitudeLeibniz}
\end{equation}

For $p=n_x+\lambda-1$, we have:
\begin{equation}
\left(\frac{d}{x\,dx}\right)^i x^p=x^{p-2i}\prod_{r=0}^{i-1}(p-2r),
\end{equation}
with the product equal to one for $i=0$.

We precompute the polynomial coefficients and use Horner's method. At each radial quadrature node, we evaluate the derivatives of $F_{12}$ and $F_{34}$ only once and reuse them in \eqref{EQ:FastAmplitudeLeibniz}. Near the origin, we compute $xG_\lambda$ directly, as described in Section~\ref{SEC:AnalyticDevelopment}.

We evaluate the contributions of the moments in \eqref{EQ:FourCentreMomentSeries} using a single quadrature.

Introducing the change of variable $u=a(s,t)x$, with $a(s,t)>0$, in the integral corresponding to the truncated series \eqref{EQ:TruncatedMomentSeries}, we obtain:
\begin{equation}
\mathcal J_\lambda^{(Q)}(s,t)
=\frac{1}{a(s,t)}\int_0^\infty
\left(\frac{u}{a(s,t)}\right)^{n_x}
F\!\left(s,t;\frac{u}{a(s,t)}\right)
\sum_{q=0}^{Q}
\frac{(-1)^q\left[vu/a(s,t)\right]^{\lambda+2q}}
{2^q q!(2\lambda+2q+1)!!}\,du.
\label{EQ:FastGroupedMoments}
\end{equation}

We evaluate \eqref{EQ:FastGroupedMoments} using Gauss--Legendre quadrature over a truncated interval and examine convergence by increasing the order and the upper integration limit. At each node, we compute the terms of the finite series recursively, avoiding separate integrations for the individual moments.

The boundary and small-frequency analyses suggest the following combined evaluation of the radial integral at each interior pair $(s,t)$, with $0<\rho_*<1$:
\begin{equation}
\mathcal J_\lambda^{\mathrm{comb}}(s,t)=
\begin{cases}
\mathcal J_\lambda^{(Q)}(s,t) & \quad \text{for } \quad \rho(s,t)\leq\rho_*\\
\mathcal J_\lambda^{\mathrm{S-DE}}(s,t) & \quad \text{for } \quad \rho(s,t)>\rho_*.
\end{cases}
\label{EQ:CombinedRadialMethod}
\end{equation}

Here $\mathcal J_\lambda^{(Q)}$ denotes the truncated moment expansion and $\mathcal J_\lambda^{\mathrm{S-DE}}$ the S-DE approximation. The choice of $\rho_*$ and $Q$ depends on the radial parameters, angular momentum and desired accuracy. The bound \eqref{EQ:MomentTruncationBound} controls the series truncation, while the quadrature parameters in each branch must be selected separately.

At high angular orders, cancellation in the $S$-transformed representation can be substantial even at intermediate frequencies, so both the working precision and the Fourier mesh should be checked.

\Needspace{8\baselineskip}
\section{Numerical Analysis and Discussion}\label{SEC:NumericalAnalysis}

We examine the accuracy and efficiency of the numerical procedures for radial integrals and complete four-centre electron-repulsion integrals over normalized STFs. The integers in parentheses in the tables denote powers of $10$. The relative error is defined by:
\begin{equation}
E_{\mathrm{rel}}=\frac{|I_{\mathrm{num}}-I_{\mathrm{ref}}|}{|I_{\mathrm{ref}}|},
\label{EQ:NumericalErrors}
\end{equation}
where $I_{\rm num}$ is the computed value of the integral and $I_{\rm ref}$ denotes the reference value, obtained using composite Gauss--Legendre quadrature applied to the original Fourier-transform representation, with radial subintervals adapted to the decay rate and frequency.
For Table~\ref{TAB:RadialSDE}, the 38- and 50-digit radial calculations differ by less than $10^{-28}$ in absolute value. For the molecular integrals in Tables~\ref{TAB:SmallVCompleteBenefit} and \ref{TAB:RefinedOuter}, the reference values computed with 50-digit arithmetic and $N_{st}=60$ agree with those obtained in extended-precision arithmetic at $N_{st}=100$, with relative differences of order $10^{-18}$ or smaller.

Table~\ref{TAB:RadialSDE} illustrates the efficiency of S-DE for oscillatory radial integrals. The parameters are chosen without necessarily satisfying the angular-momentum coupling conditions in \eqref{EQ:CompleteMolecular}.

\begin{table}[!htbp]
\centering\small
\setlength{\tabcolsep}{4.8pt}
\caption{\footnotesize Radial integrals with $s=0.999$, $R_{21}=2.5$, $R_{34}=5$, $n_x=\lambda$ and common $(\nu,n_\gamma)$ for both pairs. For D-DE, $(h,N_{\mathrm{quad}})=(0.02,901)$ for cases A--B and $(0.01,1801)$ for cases C--F. For S-DE, $\mathcal M=25$ and $N_{\mathrm{quad}}=221$. Both methods use symmetric truncation, with $N_{\mathrm{quad}}$ denoting the number of radial quadrature nodes.}
\label{TAB:RadialSDE}
\begin{tabular}{crrrrrr}
\toprule
Case & $(t,\nu,n_\gamma,\lambda,v)$ & $(\zeta_1,\zeta_2,\zeta_3,\zeta_4)$ & $\rho$ & $I_{\mathrm{ref}}$ & $E_{\rm rel}$ (D-DE) & $E_{\rm rel}$ (S-DE)\\
\midrule
A & (0.999, 5/2, 5, 0, 3) & $(1.5,1,1,1.5)$ & 12.66 & .2066614801282722(0) & $.25(-12)$ & $.48(-15)$\\
B & (0.001, 5/2, 1, 1, 2) & $(1,1.7,2,1)$ & 8.44 & .3210342217673283(-1) & $.57(-12)$ & $.12(-14)$\\
C & (0.001, 11/2, 11, 2, 2) & $(1.5,1.5,1.5,1.5)$ & 8.44 & .2959509338918383(+1) & $.34(-13)$ & $.48(-15)$\\
D & (0.001, 11/2, 9, 3, 3) & $(8,1.7,3.5,1.5)$ & 12.66 & .1730213347730977(+1) & $.15(-11)$ & $.25(-15)$\\
E & (0.001, 13/2, 9, 4, 3) & $(1.6,2.5,2.5,1.6)$ & 12.66 & .5455529757717228(+1) & $.45(-10)$ & $.39(-15)$\\
F & (0.001, 17/2, 11, 4, 3) & $(2.7,2,9,2.7)$ & 12.66 & .9242724194896679(+2) & $.81(-10)$ & $.21(-14)$\\
\bottomrule
\end{tabular}
\end{table}

In cases E and F, the ratio of the sum of the absolute values of the D-DE quadrature terms to the absolute value of their sum is of order $10^4$. Additional calculations in 50-digit arithmetic with the same quadrature parameters confirm that the larger relative errors are mainly due to the amplification of rounding errors.

For the numerical results presented in Table~\ref{TAB:SmallVCompleteBenefit}, we consider the four-centre integral $\langle1s_A\,1s_B\mid1s_C\,2p_{z,D}\rangle$ with Slater exponents $(1,1.2,1.3,1.1)$ and coordinates:
\begin{equation}
\vv{OA}=(0,0,0),\quad \vv{OB}=(1,0,0),\quad
\vv{OC}=(\tfrac12,\tfrac12,\delta),\quad
\vv{OD}=(\tfrac12,-\tfrac12,\delta),\qquad\delta=0.005.
\label{EQ:SmallVMolecularGeometry}
\end{equation}
Here $R_{21}=R_{34}=1$ and $\min v(s,t)=\delta$.

Table~\ref{TAB:SmallVCompleteBenefit} illustrates the accuracy of D-DE, S-DE and the combined method for the nearly coplanar geometry. For all three methods, the integrations over the Feynman parameters are performed using ordinary Gauss--Legendre quadrature. At $N_{st}=33$, the relative errors of D-DE and the combined method are both of order $10^{-11}$. Increasing the outer quadrature order to 49 reduces these errors to order $10^{-14}$ or smaller. At $N_{st}=65$ and $\mathcal M=35$, using the moment expansion for $\rho\leq0.4$ reduces the relative error of S-DE from approximately $10^{-4}$ to $10^{-14}$. On the same outer grid at $\mathcal M=60$, the relative error falls below $10^{-11}$ for S-DE alone and remains of order $10^{-14}$ for the combined method. D-DE gives a relative error of order $10^{-15}$ at $N_{st}=65$. Thus, the combined method achieves an accuracy comparable to that of D-DE without increasing the resolution of the S-DE quadrature.

The truncation error bound in \eqref{EQ:MomentTruncationBound} indicates that the contribution of series truncation to the absolute error is of order $10^{-23}$ or smaller and therefore does not limit the accuracy of the reported results.

\begin{table}[!htbp]
\centering\small
\setlength{\tabcolsep}{5pt}
\caption{\footnotesize Four-centre integral $\langle1s_A\,1s_B\mid1s_C\,2p_{z,D}\rangle$ for the nearly coplanar geometry with $\delta=0.005$. D-DE uses $h=0.01$ and truncation indices $\pm660$. For S-DE, $h=\pi/\mathcal M$ and the symmetric truncation indices are obtained by rounding $4.6\mathcal M$ to the nearest integer. For $\rho\leq0.4$, the combined method uses $Q=12$ and Gauss--Legendre integration on $0\leq a(s,t)x\leq72$ with successive orders 64, 128 and 256 and scaled tolerance $3\times10^{-13}$. All moment evaluations reached order 256. All relative errors are calculated with respect to the high-precision reference value $I_{\rm ref}=-.3754747626182068(-3)$.}
\label{TAB:SmallVCompleteBenefit}
\begin{tabular}{rrrrrr}
\toprule
$N_{st}$ & $\mathcal M$ & $I_{\rm comb}$ & $E_{\rm rel}$ (D-DE) & $E_{\rm rel}$ (S-DE) & $E_{\rm rel}$ (combined)\\
\midrule
33 & 35 & $-.3754747626048096(-3)$ & $.36(-10)$ & $.30(-3)$ & $.36(-10)$\\
49 & 35 & $-.3754747626182080(-3)$ & $.11(-13)$ & $.14(-3)$ & $.32(-14)$\\
65 & 25 & $-.3754747626182833(-3)$ & $.98(-15)$ & $.31(-1)$ & $.20(-12)$\\
65 & 35 & $-.3754747626182037(-3)$ & $.98(-15)$ & $.79(-4)$ & $.83(-14)$\\
65 & 60 & $-.3754747626182032(-3)$ & $.98(-15)$ & $.52(-11)$ & $.96(-14)$\\
\bottomrule
\end{tabular}
\end{table}

For the four-centre electron-repulsion integrals presented in Table~\ref{TAB:RefinedOuter}, we consider the centres of C$_2$H$_2$, BH$_3$, CH$_4$ and SF$_6$ in the order $(\mathrm H_1,\mathrm C_1,\mathrm C_2,\mathrm H_2)$, $(\mathrm B,\mathrm H_1,\mathrm H_2,\mathrm H_3)$, $(\mathrm C,\mathrm H_1,\mathrm H_2,\mathrm H_3)$ and $(\mathrm F_1,\mathrm F_2,\mathrm F_3,\mathrm F_4)$, respectively. The coordinates, in bohr, are:
\begin{equation}
\begin{aligned}
\mathrm{C_2H_2}:&\ (0,0,-3.1425),\ (0,0,-1.1405),\ (0,0,1.1405),\ (0,0,3.1425),\\
\mathrm{BH_3}:&\ (0,0,0),\ (0,0,2.25),\ (b,0,-1.125),\ (-b,0,-1.125),\quad b=1.125\sqrt3,\\
\mathrm{CH_4}:&\ (0,0,0),\ (c,c,c),\ (c,-c,-c),\ (-c,c,-c),\quad c=2.0665/\sqrt3,\\
\mathrm{SF_6}:&\ (d,0,0),\ (0,d,0),\ (-d,0,0),\ (0,-d,0),\quad d=2.88769.
\end{aligned}
\label{EQ:BenchmarkGeometries}
\end{equation}

The results in Table~\ref{TAB:RefinedOuter} are obtained using S-DE and ordinary Gauss--Legendre quadrature in both Feynman variables. Increasing the outer quadrature orders confirms the numerical stability of the results, with relative errors with respect to $I_{\rm ref}$ of order $10^{-14}$ or smaller for all six molecular integrals. Increasing the radial truncation indices has a negligible effect at the precision reported.

The reference values $I_{\rm G}$ are obtained using Gaussian expansions and the McMurchie--Davidson method. The number of Gaussians per orbital is increased from 26 to at most 120 until three consecutive calculations agree within $\max(10^{-13},10^{-12}|I|)$. The absolute differences between $I_{\rm num}$ and $I_{\rm G}$ are of order $10^{-15}$ or smaller for all six molecular integrals. The earlier acetylene values of Safouhi and Berlu \cite{Safouhi23} differ from the present values by relative amounts of order $10^{-7}$, $10^{-9}$ and $10^{-9}$, respectively.

\begin{table}[!htbp]
\centering
\small
\setlength{\tabcolsep}{6pt}
\renewcommand{\arraystretch}{1.2}
\caption{\footnotesize Four-centre electron-repulsion integrals over normalized STFs evaluated using S-DE with $\mathcal M=35$ and truncation indices $\pm160$. The numerical values $I_{\rm num}$ are compared with the independent Gaussian reference values $I_{\rm G}$. The absolute differences are calculated before rounding the displayed results.}
\label{TAB:RefinedOuter}
\resizebox{\linewidth}{!}{%
\begin{tabular}{lcrrrr}
\toprule
Molecular integral & $(\zeta_1,\zeta_2,\zeta_3,\zeta_4)$ & $N_{st}$ & $I_{\rm num}$ & $I_{\rm G}$ & $|I_{\rm num}-I_{\rm G}|$\\
\midrule
C$_2$H$_2$: $\langle1s\,1s\mid1s\,1s\rangle$ & $(1,5.636105,5.636105,1)$ & 88               & $ .258403147961823(-2)$ & $ .25840314796183(-2)$ & $.10(-15)$\\
C$_2$H$_2$: $\langle1s\,2s\mid2s\,1s\rangle$ & $(1,1.346562,1.346562,1)$ & 60               & $ .913277985974875(-1)$ & $ .91327798597488(-1)$ & $.97(-15)$\\
C$_2$H$_2$: $\langle1s\,2p_z\mid2p_z\,1s\rangle$ & $(1,1.581274,1.581274,1)$ & 56      & $-.327338167923849(-1)$ & $-.32733816792384(-1)$ & $.35(-15)$\\
BH$_3$: $\langle2p_z\,1s\mid1s\,1s\rangle$ & $(1.22603,1,1,1)$ & 54                                  & $ .306775185424318(-1)$ & $ .30677518542431(-1)$ & $.44(-15)$\\
CH$_4$: $\langle2p_z\,1s\mid1s\,1s\rangle$ & $(1.581274,1,1,1)$ & 54                                & $ .198498612118431(-1)$ & $ .19849861211842(-1)$ & $.31(-15)$\\
SF$_6$: $\langle2p_z\,2p_z\mid2p_z\,2p_z\rangle$ & $\zeta_i=2.56151$ & 44                     & $ .320175851275976(-5)$ & $ .32017585127552(-5)$ & $.45(-17)$\\
\bottomrule
\end{tabular}%
}
\end{table}

Table~\ref{TAB:Rule} illustrates the effect of the sine-squared changes of variables on the convergence of the quadrature in the Feynman parameters, using S-DE with fixed radial quadrature parameters. For the all-$1s$ acetylene integral, the sine-squared transformation reduces the relative error by more than three orders of magnitude at $N_{st}=32$ and achieves a relative error of order $10^{-15}$ at $N_{st}=48$. For the integral involving $2p_z$ orbitals, the transformation improves the accuracy at $N_{st}=16$ and 32, whereas both quadrature rules yield relative errors of order $10^{-14}$ or smaller at $N_{st}=48$. Increasing $\mathcal M$ and the radial truncation indices has a negligible effect at the precision reported.

\begin{table}[!htbp]
\centering
\setlength{\tabcolsep}{16pt}
\renewcommand{\arraystretch}{1.2}
\caption{\footnotesize Effect of the sine-squared changes of variables on the convergence of the quadrature in the Feynman parameters for two four-centre electron-repulsion integrals of acetylene. The radial integrals are evaluated using S-DE with $\mathcal M=35$ and truncation indices $\pm160$. GL and SS denote ordinary Gauss--Legendre quadrature and Gauss--Legendre quadrature combined with the sine-squared transformation, respectively. }
\label{TAB:Rule}
\resizebox{\linewidth}{!}{%
\begin{tabular}{lrrrrr}
\toprule
Integral & $N_{st}$ & $I_{\rm num}^{\rm GL}$ & $E_{\rm rel}^{\rm GL}$ & $I_{\rm num}^{\rm SS}$ & $E_{\rm rel}^{\rm SS}$\\
\midrule
$\langle1s\,1s\mid1s\,1s\rangle$ & 16 & $.25938904626819355(-2)$ & $.38(-2)$ & $.25840695480131670(-2)$ & $.15(-4)$\\
$\langle1s\,1s\mid1s\,1s\rangle$ & 32 & $.25840318507790332(-2)$ & $.14(-6)$ & $.25840314795073315(-2)$ & $.43(-10)$\\
$\langle1s\,1s\mid1s\,1s\rangle$ & 48 & $.25840314796260820(-2)$ & $.30(-11)$ & $.25840314796183625(-2)$ & $.84(-15)$\\
$\langle1s\,2p_z\mid2p_z\,1s\rangle$ & 16 & $-.32733816444094670(-1)$ & $.11(-7)$ & $-.32733816977366714(-1)$ & $.57(-8)$\\
$\langle1s\,2p_z\mid2p_z\,1s\rangle$ & 32 & $-.32733816792361550(-1)$ & $.73(-12)$ & $-.32733816792384733(-1)$ & $.19(-13)$\\
$\langle1s\,2p_z\mid2p_z\,1s\rangle$ & 48 & $-.32733816792385177(-1)$ & $.54(-14)$ & $-.32733816792385115(-1)$ & $.73(-14)$\\
\bottomrule
\end{tabular}%
}
\end{table}

As an application of the corner asymptotics to a complete molecular integral, we consider the all-$1s$ acetylene integral with the geometry in \eqref{EQ:BenchmarkGeometries} and unit Slater exponents. The radial kernel integrated over the complete Feynman domain is:
\begin{equation}
K(x)=\int_0^1\int_0^1 s(1-s)t(1-t)A_0(s,t;x)j_0(v(s,t)x)\,ds\,dt.
\label{EQ:IntegratedRadialKernel}
\end{equation}

Here $p=q=1$ and $n_x=\lambda=0$. With $C$ the common endpoint coefficient in \eqref{EQ:EndpointCoefficient}, summing the four localized corner contributions gives:
\begin{equation}
K(x)=\frac{C^2}{x^8}\sum_{i,j=0}^{1}j_0(v_{ij}x)+o(x^{-9}),\quad\textrm{where}\quad v_{ij}=v(i,j).
\label{EQ:FourCornerContribution}
\end{equation}

Since all $v_{ij}>0$, we have $K(x)=O(x^{-9})$. Thus, despite the exponential decay of the radial amplitude for fixed interior Feynman parameters, the radial kernel integrated over the complete Feynman domain exhibits algebraic decay arising from the four corner contributions.

To examine the effect of quadrature resolution at small frequencies, we consider $\lambda=2$ and $\rho=0.01$ and perform S-DE calculations using 60-digit arithmetic. With truncation indices $\pm\operatorname{round}(4.6\mathcal M)$, the relative errors are $1.26\times10^6$ and $7.10\times10^{-5}$ for $\mathcal M=25$ and $60$, respectively. These results show that increasing arithmetic precision alone does not overcome inadequate quadrature resolution at small frequencies. This provides an additional motivation for using the moment expansion, which avoids both cancellation in the $S$-transformed representation and the quadrature resolution difficulties associated with the Fourier-type DE transformation.

To assess the accuracy of S-DE for larger angular-momentum indices, we extend the radial tests of Figure~\ref{FIG:DirectSDEComparison} to $\lambda=8,10,12$ and $\rho=1,1.25,1.5$. Using 38-digit arithmetic and $\mathcal M=85$, S-DE achieves relative errors of order $10^{-15}$ or smaller in all nine cases.

We now examine the accuracy and efficiency of the moment expansion for radial integrals with small frequencies. Using the radial parameters of Figure~\ref{FIG:DirectSDEComparison}, we consider 80 integrals with $n_x=\lambda=0,\ldots,4$, $s=t=0.5$ or $0.001$, and $\rho=0.001,0.01,0.03,0.05,0.1,0.2,0.3,0.4$. The moments are evaluated using Gauss--Legendre quadrature over $0\leq a(s,t)x\leq72$, and the moment expansion is truncated at $Q=12$. For D-DE, we use symmetric truncation indices $\pm\operatorname{round}(8/h)$.

For these 80 radial integrals, we compare the computational efficiency of D-DE and the moment expansion at two predetermined levels of relative accuracy, $10^{-10}$ and $10^{-13}$. Both methods attain each accuracy level for all the integrals considered. The median ratios of the D-DE execution times to those of the moment expansion are 4.35 and 4.08, respectively. 

At $\rho=0.4$, the estimated relative truncation error of the moment expansion is of order $10^{-18}$.

We also consider the overlapping $AC|BD$ pairing of acetylene with four $1s$ orbitals, geometry \eqref{EQ:BenchmarkGeometries} and Slater exponents of $1$ for hydrogen and $1.346562$ for carbon. In this case, the frequency vanishes along a line in the Feynman parameter domain. With $N_{st}=60$, $\mathcal M=35$, $Q=12$ and $\rho_*=0.4$, the combined method agrees with the Gaussian reference value to a relative difference of order $10^{-13}$.

For the four molecular integrals containing $2p_z$ orbitals in Table~\ref{TAB:RefinedOuter}, the compiled finite-polynomial amplitude reduces the computation time by an average factor of 3.92 relative to the scaled-Bessel derivative recurrence. Both use $xG_\lambda$, ordinary Gauss--Legendre quadrature ($N_{st}=17$ for C$_2$H$_2$, BH$_3$ and CH$_4$, and $7$ for SF$_6$), $\mathcal M=35$ and truncation indices $\pm160$. Ratios are based on median timings over five runs, excluding compilation; results agree within $1.1\times10^{-15}$ relative.

\section{Conclusions}

In this contribution, we investigate the asymptotic behaviour and numerical evaluation of four-centre electron-repulsion integrals over $B$ functions. We establish the nonuniformity of the exponential decay of the radial integrands over the Feynman parameter domain and derive the asymptotic behaviour of the endpoint and corner contributions, with and without the angular factor. Angular cancellation may lead to faster decay than that predicted by the radial contribution. These results explain the numerical difficulties encountered in the evaluation of the radial integrals near the boundaries of the Feynman parameter domain.

For small frequencies, we establish the exact convergence domain of the moment expansion for the molecular indices and derive a bound for its truncation error. The cancellation identities for the $S$-transformed amplitude explain the ill-conditioning of the sine representation as the frequency tends to zero, in contrast to the original representation. The corner analysis identifies a guaranteed region for the moment expansion and explains the effect of the sine-squared transformation on the frequency-to-decay ratio. Using finite representations of half-integer Macdonald functions and analytic recurrence relations, we develop efficient procedures for evaluating the $S$-transformed amplitude and several moments simultaneously.

The numerical results confirm the asymptotic estimates and illustrate the substantial reduction in the number of radial quadrature nodes achieved using S-DE for highly oscillatory integrals. The radial benchmarks illustrate the computational efficiency of the moment expansion at small frequencies. The nearly coplanar and overlapping molecular geometries demonstrate the effectiveness of combining S-DE with the moment expansion when the frequency becomes small or vanishes. The frequency-to-decay ratio provides a criterion for selecting the appropriate representation. For the all-$1s$ acetylene integral at $N_{st}=32$, the sine-squared transformation reduces the absolute outer-quadrature discrepancy by more than three orders of magnitude.

The numerical results for complete molecular integrals agree with the reference values, with the combination of S-DE and the moment expansion reducing the relative error by nearly ten orders of magnitude for the nearly coplanar geometry.

These methodological advances contribute to the ongoing development of a software package for molecular electronic structure calculations using exponential-type functions (ETFs) as basis functions.

\section*{Statements and Declarations}

\textbf{Acknowledgements.} The author would like to express his sincere gratitude to Ury Segal, Founder and Director of Quantum Endeavors, and Honorary Research Associate in the Department of Computer Science at the University of British Columbia, for his insightful comments, valuable suggestions and for providing the Gaussian reference values.

\textbf{Funding.} This research was supported by the Natural Sciences and Engineering Research Council of Canada (NSERC), Grant RGPIN-2016-04317 (extended to 2026).

\textbf{Competing interests.} The author declares no competing interests.

\textbf{Data availability.} No datasets were generated or analyzed during the current study.

\textbf{Ethics statement.} This research does not require ethical approval.


\begin{thebibliography}{99}
\setlength{\itemsep}{0.4ex}

\bibitem{Trivedi-Steinborn-27-670-83}
H.P. Trivedi and E.O. Steinborn.
\newblock {Fourier} transform of a two-center product of exponential-type
  orbitals. Application to one- and two-electron multicenter integrals.
\newblock {\em Phys. Rev. A.}, 27:670--679, 1983.

\bibitem{Grotendorst-Steinborn-38-3857-88}
J.~Grotendorst and E.O. Steinborn.
\newblock Numerical evaluation of molecular one- and two-electron multicenter
  integrals with exponential-type orbitals via the {Fourier}-transform method.
\newblock {\em Phys. Rev. A.}, 38:3857--3876, 1988.

\bibitem{Steinborn-Homeier-24-349-90}
E.O. Steinborn and H.H.H. Homeier.
\newblock M\"{o}bius-type quadrature of electron repulsion integrals with {$B$}
  functions.
\newblock {\em Int. J. Quantum Chem.}, 38(S24):349--363, 1990.

\bibitem{Safouhi9}
H.~Safouhi.
\newblock The properties of sine, spherical {Bessel} and reduced {Bessel} functions for improving convergence of semi-infinite very oscillatory integrals: the evaluation of three-centre nuclear attraction integrals over {$B$} functions.
\newblock {\em J. Phys. A: Math. Gen.}, 34(13):2801--2818, 2001.

\bibitem{Safouhi10}
H.~Safouhi.
\newblock Efficient and rapid numerical evaluation of the two-electron,
  four-center {Coulomb} integrals using nonlinear transformations and useful
  properties of sine and {Bessel} functions.
\newblock {\em J. Comput. Phys.}, 176(1):1--19, 2002.

\bibitem{Safouhi20}
L.~Berlu and H.~Safouhi.
\newblock Multicentre two-electron {Coulomb} and exchange integrals over
  {Slater} functions evaluated using a generalized algorithm based on nonlinear
  transformations.
\newblock {\em J. Phys. A: Math. Gen.}, 37:3393--3410, 2004.

\bibitem{Safouhi17}
L.~Berlu, H.~Safouhi, and P.~Hoggan.
\newblock Fast and accurate evaluation of three-center two-electron {Coulomb},
  hybrid and three-center nuclear attraction integrals over {Slater} type
  orbitals using the ${S}\bar{D}$ transformation.
\newblock {\em Int. J. Quantum Chem.}, 99(4):221--235, 2004.

\bibitem{Safouhi38}
H.~Safouhi.
\newblock {Bessel}, sine and cosine functions and extrapolation methods for
  computing molecular multi-center integrals.
\newblock {\em Numer. Algor.}, 54:141--167, 2010.

\bibitem{Safouhi55}
J.~Lovrod and H.~Safouhi.
\newblock Double exponential transformation for computing three-center nuclear attraction integrals.
\newblock {\em Mol. Phys.}, 118(4):e1619854, 2020.

\bibitem{Safouhi58}
J.~Lovrod and H.~Safouhi.
\newblock Computing four-center two-electron {Coulomb} integrals using
  exponential transformations and trapezoidal rule.
\newblock {\em EPJ Web of Conferences}, 226:01009, 2020.

\bibitem{Safouhi-IJQC-26}
H.~Safouhi.
\newblock The {$S$} and double-exponential transformations with a moment
  expansion for three-centre {Coulomb} and hybrid integrals.
\newblock arXiv:2611.23965, 2026. \url{https://arxiv.org/abs/2611.23965}.

\bibitem{Dang-Wilson-Zimmerman-43-1680-22}
D.-K.~Dang, L.~W.~Wilson and P.~M.~Zimmerman.
\newblock The numerical evaluation of {Slater} integrals on graphics processing units.
\newblock {\em J. Comput. Chem.}, 43(25):1680--1689, 2022.
\url{https://doi.org/10.1002/jcc.26968}.

\bibitem{Yu-Si-Zhou-123-e27128-23}
T.~Yu, Y.~Si and J.~Zhou.
\newblock General expressions of molecular multicenter integrals for {Slater}-type orbitals.
\newblock {\em Int. J. Quantum Chem.}, 123(15):e27128, 2023.
\url{https://doi.org/10.1002/qua.27128}.

\bibitem{Stark-Meier-Hatch-Kammeraad-Dang-Zimmerman-47-e70291-26}
A.~Stark, N.~Meier, J.~Hatch, J.~A.~Kammeraad, D.-K.~Dang and P.~M.~Zimmerman.
\newblock Numerical integration of {Slater} basis functions over prolate spheroidal grids.
\newblock {\em J. Comput. Chem.}, 47(1):e70291, 2026.
\url{https://doi.org/10.1002/jcc.70291}.

\bibitem{Kaur-Chen-Luhana-Silberman-Ewert-Bunger-Segal-Greif-47-e70472-26}
A.~Kaur, W.~Chen, G.~K.~Luhana, L.~Silberman, M.~Ewert, A.~B\"unger, U.~Segal and C.~Greif.
\newblock Fast and accurate {GPU}-accelerated computation of two-electron four-center {Coulomb} repulsion integrals.
\newblock {\em J. Comput. Chem.}, 47(20):e70472, 2026.
\url{https://doi.org/10.1002/jcc.70472}.

\bibitem{Chen-Silberman-Segal-Greif-26} 
W.~Chen, L.~Silberman, U.~Segal and C.~Greif.
\newblock {Fourier} transform-based computation of two-electron four-center {Coulomb} repulsion integrals.
\newblock arXiv:2610.12608, 2026.
\url{https://arxiv.org/abs/2610.12608}.

\bibitem{Ruiz-25}
M.~B.~Ruiz.
\newblock High-precision analytical evaluation of one-electron two-center overlap integrals over {Slater} orbitals.
\newblock {\em Advances in Quantum Chemistry}, 2025.
\url{https://doi.org/10.1016/bs.aiq.2025.03.012}.

\bibitem{Filter-Steinborn-18-1-78}
E.~Filter and E.O. Steinborn.
\newblock Extremely compact formulas for molecular two-center one-electron
  integrals and {Coulomb} integrals over {Slater}-type atomic orbitals.
\newblock {\em Phys. Rev. A.}, 18(1):1--11, 1978.

\bibitem{DLMF-26}
{NIST Digital Library of Mathematical Functions}.
\newblock National Institute of Standards and Technology,
  \url{https://dlmf.nist.gov/}, Release 1.2.8 of 2026-09-15, 2026.
\newblock F.~W.~J. Olver, A.~B. {Olde Daalhuis}, D.~W. Lozier, B.~I. Schneider,
  R.~F. Boisvert, C.~W. Clark, B.~R. Miller, B.~V. Saunders, H.~S. Cohl, and
  M.~A. McClain, eds.

\bibitem{Slater-36-57-30}
J.C. Slater.
\newblock Atomic shielding constants.
\newblock {\em Phys. Rev.}, 36(1):57--64, 1930.

\bibitem{Takahasi-Mori-9-721-74}
H.~Takahasi and M.~Mori.
\newblock Double exponential formulas for numerical integration.
\newblock {\em Publ. RIMS, Kyoto Univ.}, 9(3):721--741, 1974.

\bibitem{Mori-41-897-05}
M.~Mori.
\newblock Discovery of the double exponential transformation and its
  developments.
\newblock {\em Publ. RIMS, Kyoto Univ.}, 41(4):897--935, 2005.

\bibitem{Safouhi11}
H.~Safouhi.
\newblock An extremely efficient approach for accurate and rapid evaluation of
  three-centre two-electron {Coulomb} and hybrid integrals over {$B$}
  functions.
\newblock {\em J. Phys. A: Math. Gen.}, 34:881--902, 2001.

\bibitem{Ooura-Mori-112-229-99}
T.~Ooura and M.~Mori.
\newblock A robust double exponential formula for {Fourier}-type integrals.
\newblock {\em J. Comput. Appl. Math.}, 112:229--241, 1999.

\bibitem{Safouhi23}
H.~Safouhi and L.~Berlu.
\newblock Convergence improvement of two-electron four-center {Coulomb} and
  exchange integrals over {Slater} type orbitals.
\newblock {\em Int. Elec. J. Mol. Design}, 3(11):728--736, 2004.

\end{thebibliography}

\end{document}